\documentclass[10pt,%
 twocolumn,
superscriptaddress,
bibnotes,
 amsmath,amssymb,
 aps,
 prx,
floatfix,
]{revtex4-2}

\usepackage{graphicx}
\usepackage{amsmath}
\usepackage{dcolumn}
\usepackage{bm}
\usepackage{tikz-cd}
\usepackage[percent]{overpic}
\usepackage{ragged2e}
\usepackage{mathrsfs}
\usepackage{algorithm2e}
\usepackage{amsmath}
\usepackage{booktabs} 
\usepackage{multirow} 
\usepackage{array}
\usepackage{enumitem}
\usepackage{xcolor}

\begin{document}

\title{Complementary Roles of Probability Currents and Irreversibility in L\'evy Active Matter}

\author{Yuanfei Huang}
\affiliation{Asia Pacific Center for Theoretical Physics, Pohang, 37673, Republic of Korea}
\author{Jong-Min Park}
\email{jongmin.park@apctp.org}
\affiliation{Asia Pacific Center for Theoretical Physics, Pohang, 37673, Republic of Korea}
\affiliation{Department of Physics, Pohang University of Science and Technology, Pohang 37673, Republic of Korea}

\begin{abstract}
We develop a thermodynamic framework for overdamped systems driven by thermal fluctuations and active L\'evy jumps. In passive overdamped Langevin systems, broken detailed balance and nonvanishing stationary probability currents are equivalent hallmarks of nonequilibrium. Active L\'evy jumps can break this equivalence, allowing detailed balance to be broken even when the total probability current vanishes. This distinction motivates the comparison of two definitions of entropy production, one quantifying the magnitude of the probability current and the other measuring trajectory irreversibility. The two entropy productions have different vanishing conditions, with no universal ordering between their mean values. For each definition, we generalize the excess--housekeeping decomposition and derive bounds on extractable work, the magnitude of mean time-integrated currents, and the apparent efficiency of active engines, as well as a trade-off relation between power and efficiency. The irreversibility-based entropy production further yields generalized Crooks and Jarzynski relations, while the current-based entropy production admits a generalized lower bound under constraints on position moments. The work bounds reveal that additional extractable work depends on the direction of the jump-induced probability current. For symmetric jump statistics, no matter how much energy is supplied by the active reservoir, work extraction cannot exceed the passive bound if the jump-induced contribution to the probability current is orthogonal to either the total probability current or the external force. Using several model systems, we demonstrate that equilibrium free-energy differences can be inferred from generalized work fluctuation relations even in the presence of active noise and that bounds based on excess entropy production and position moments can further tighten the bounds on work extraction. We also show that varying the process duration can reverse the ordering of the work bounds associated with the two definitions of entropy production. In particular, each bound can be asymptotically attained under distinct driving conditions in which one mean entropy production vanishes while the other diverges, with the mean extracted work remaining finite and positive. Our results reveal the complementary roles of probability current and trajectory irreversibility in determining the thermodynamic limits of energy conversion in active systems.
\end{abstract}

\maketitle

\section{Introduction}
\label{sec:introduction}

Understanding the thermodynamics of microscopic systems subject to thermal fluctuations provides a theoretical basis for explaining how microscopic devices operate and how their performance can be improved.
Stochastic thermodynamics provides such a framework by defining thermodynamic quantities as functions of individual stochastic trajectories~\cite{seifert2012stochastic,sekimoto1998langevin,seifert2005entropy}.
Within this framework, entropy production quantifies trajectory irreversibility and plays a crucial role in many thermodynamic constraints~\cite{seifert2012stochastic}.
In standard overdamped Langevin dynamics describing systems coupled to an equilibrium thermal bath, entropy production has equivalent representations based on trajectory irreversibility and probability currents~\cite{seifert2012stochastic}.
This equivalence reveals that vanishing stationary probability currents and detailed balance are equivalent conditions for equilibrium~\cite{seifert2012stochastic}.
The entropy production vanishes along every trajectory at equilibrium and thus provides a quantitative measure of nonequilibrium dynamics~\cite{seifert2005entropy,seifert2012stochastic}.
However, the relation between vanishing probability
current and detailed balance becomes more subtle
for systems coupled to nonequilibrium environments
~\cite{fodor2016how,mandal2017entropy,caprini2018comment,
mandal2018reply,dabelow2019irreversibility,
caprini2019entropy,metzger2026revisiting}.
This raises the question of whether vanishing
probability current still implies detailed balance
in Markovian systems with active jumps.

A major achievement of stochastic thermodynamics is the discovery of universal relations for nonequilibrium systems.
These include fluctuation theorems~\cite{jarzynski1997nonequilibrium,crooks1999entropy,seifert2005entropy,noh2012fluctuation}, thermodynamic uncertainty relations~\cite{barato2015thermodynamic,gingrich2016dissipation,horowitz2017proof,gingrich2017inferring,koyuk2018generalization,lee2019thermodynamic,koyuk2020thermodynamic,lee2021universal,park2021thermodynamic,kwon2024unified},
thermodynamic speed limits~\cite{shiraishi2018speed,gupta2020tighter,van2021geometrical,lee2022speed,ito2020stochastic,dechant2022minimum,van2023thermodynamic,lee2025speed}, entropic bounds~\cite{dechant2018current,lee2023multidimensional}, power--efficiency trade-off relations~\cite{shiraishi2016universal,pietzonka2018universal,lee2020exactly,chun2025power}, kinetic uncertainty relations~\cite{di2019kinetic}, and fluctuation-response inequalities~\cite{dechant2020fluctuation,kwon2025fluctuation,kwon2026nonequilibrium,chun2026fluctuation}.
These relations establish symmetries of the distributions of thermodynamic quantities or quantitative constraints among relevant physical observables.
These advances have motivated continuing efforts to extend stochastic thermodynamics and universal thermodynamic relations beyond standard Langevin dynamics to more general stochastic processes incorporating nonequilibrium environments~\cite{kanazawa2012stochastic,dabelow2019irreversibility,oh2023effects,faria2025nonequilibrium,park2026role}.

Active matter provides a prominent example in which such extensions are needed.
Active particles continuously consume energy to generate motion and can thereby drive the surrounding medium out of equilibrium~\cite{chen2007fluctuations,palacci2010sedimentation,lauga2012dance,marchetti2013hydrodynamics,maggi2014generalized,bechinger2016active,lee2021geometry}.
The resulting nonequilibrium fluctuations can produce behavior that is not captured by a conventional Langevin description.
For example, experiments have demonstrated that microscopic engines operating in active baths containing bacteria can achieve higher performance than their passive counterparts~\cite{krishnamurthy2016micrometre}, leading to numerous theoretical studies on active engine models~\cite{zakine2017stochastic,saha2018stochastic,pietzonka2019autonomous,ekeh2020thermodynamic,lee2020brownian,holubec2020active,fodor2021active,gronchi2021optimization,lee2022effects,wiese2024modeling}.

Active matter also exhibits motility-induced phase separation in the absence of attractive interactions~\cite{marchetti2013hydrodynamics,fodor2018non}, directed motion that arises from the rectification of active motion by asymmetric boundaries without an externally imposed mechanical drive~\cite{bechinger2016active}, and noise-induced acceleration of molecular motors~\cite{ezber2020dynein,ariga2021noise,ariga2024nonthermal}.
Understanding these phenomena from a thermodynamic perspective reveals the need for extensions of entropy production and thermodynamic relations that account for active noise~\cite{esposito2010three,van2010three,dabelow2019irreversibility,pietzonka2019autonomous,datta2022second}.
Active fluctuations are often characterized by temporal correlations
or non-Gaussian statistics
~\cite{wu2000particle,zakine2017stochastic,leptos2009dynamics,
kurihara2017non,fodor2018non,wiese2024active}.
Active Ornstein--Uhlenbeck particles
~\cite{wu2000particle,martin2021statistical},
active Brownian particles~\cite{bechinger2016active},
and run-and-tumble particles
~\cite{detcheverry2017generalized,bressloff2025stochastic}
have been widely used to describe these features.
L\'evy walks~\cite{zaburdaev2015levy} have also been
used to describe the motion of microorganisms
~\cite{ariel2015swarming,huo2021swimming,sang2022single,li2025biased},
intracellular cargo transport
~\cite{chen2015memoryless,song2018neuronal},
and chemotactic behavior
~\cite{matthaus2009coli,matthaus2011origin}.
In these models, particle trajectories are typically
continuous in space.

By contrast, L\'evy jump noise provides a model for
impulsive active forcing and discontinuous displacements
induced by active environments~\cite{applebaum2009levy}.
Non-Gaussian jump noise can emerge from microscopic
interactions between a tracer particle and an athermal
environment
~\cite{kanazawa2015minimal,kanazawa2015asymptotic,
kanazawa2017statistical}.
Such impulsive fluctuations have been implemented
experimentally by applying random force pulses to a
Brownian particle~\cite{park2020rapid}.
Jump-diffusion dynamics have also been used to describe
the experimentally observed motion of colloidal particles
in suspensions of swimming microorganisms
~\cite{williams2022confinement}.
Systems driven by thermal fluctuations and active jumps
have been studied theoretically to understand their
statistical and thermodynamic properties
~\cite{kanazawa2013heat,zakine2017stochastic,dibello2024brownian}.
Extensions of entropy production and fluctuation
relations to systems driven by such active jump
fluctuations have attracted attention
~\cite{touchette2007fluctuation,touchette2009anomalous,
baule2009fluctuation,budini2012generalized,
lucente2023statistical,zhang2025entropy,huang2026entropy}.

Here, we examine how active L\'{e}vy jumps modify the connection between probability currents, trajectory irreversibility, and thermodynamic constraints in overdamped systems coupled to a thermal bath.
We compare the current-based entropy production introduced in Ref.~\cite{huang2026entropy} with the entropy production defined from trajectory irreversibility.
The corresponding mean entropy productions vanish under different conditions, reflecting the fact that the stationary probability current can vanish even when detailed balance is broken.
We also derive excess--housekeeping decompositions and generalized thermodynamic relations, including second-law inequalities, entropic bounds, bounds on the apparent efficiency of active engines, and power--efficiency trade-off relations.
In our framework, generalized work fluctuation relations are also derived for the irreversibility-based entropy production, whereas a generalized lower bound under constraints on position moments~\cite{singh2024inferring} is obtained for the current-based entropy production.
These findings are illustrated through several examples, demonstrating that our formalism can be used to infer equilibrium free-energy differences and obtain tight upper bounds on extractable work.

The remainder of this paper is organized as follows.
In Sec.~II, we review entropy production in conventional
Langevin dynamics.
In Sec.~III, we compare the two entropy productions in
systems driven by active L\'evy noise and derive their
excess--housekeeping decompositions.
In Sec.~IV, we derive generalized thermodynamic relations
associated with the two entropy productions.
In Sec.~V, we illustrate these relations through several
examples.
Finally, we conclude in Sec.~VI.

\section{Entropy production in passive Langevin dynamics}
\label{sec:thermal}

For thermal overdamped dynamics, probability currents and path irreversibility give the same entropy production. We first recall this equivalence for the Langevin equation
\begin{equation}\label{eq:Langevin_passive}
    \dot{\bm x} (t) = \frac{1}{\gamma} \bm{f} (\bm{x} (t), \bm{\lambda} (t) ) + \sqrt{\frac{2T}{\gamma}} \bm{\xi}_\mathrm{th}(t),
\end{equation}
where $\bm{x} (t)$ is the particle position at time $t$, $\gamma$ is the damping coefficient, $\bm{f} (\bm{x}, \bm{\lambda}(t))$ is the external force, $\bm{\lambda} (t)$ is the time-dependent protocol, $T$ is the temperature of the thermal reservoir, and $\bm{\xi}_\mathrm{th}(t)$ is the white Gaussian noise.
Hereafter we set the Boltzmann constant $k_\mathrm{B}=1$ and use $\beta = 1/T$, for brevity.
For convenience, we use $\bm f(\bm x,\bm\lambda(t))$ and $\bm f(\bm x,t)=\bm f (\bm x,\bm\lambda(t))$ interchangeably, and adopt the same convention for $U$ and $\bm f_\mathrm{nc}$.
The Gaussian noise satisfies
\begin{equation}
    \langle \bm{\xi}_\mathrm{th}(t) \bm{\xi}_\mathrm{th}^{\mathsf T}(t') \rangle = \mathbf{I} \delta(t-t'),
\end{equation}
where $\mathbf{I}$ is the identity matrix and the superscript $\mathsf{T}$ denotes the transpose.

The corresponding Fokker-Planck equation for the probability density $P(\bm{x},t)$ is
\begin{equation}
    \partial_t P(\bm{x},t)=-\bm{\nabla}^{\mathsf T} \bm{J}(\bm{x},t),
\end{equation}
where the probability current is defined by
\begin{equation}\label{def:prob_flux_passive}
    \bm{J}(\bm{x},t)= \frac{1}{\gamma} \left (\bm{f}(\bm{x},t) - T \bm{\nabla} \right) P(\bm{x},t).
\end{equation}
The external force has conservative and nonconservative contributions,
\begin{eqnarray}\label{eq:force_decomposition}
    \bm{f} (\bm{x}, \bm{\lambda} (t))
    = -\bm{\nabla} U (\bm{x}, \bm{\lambda} (t)) + \bm{f}_\mathrm{nc} (\bm{x}, \bm{\lambda} (t)),
\end{eqnarray}
where the first term corresponds to the conservative part induced by the potential $U(\bm{x}, \bm{\lambda} (t))$ and the second term is the nonconservative force.
By adopting the potential energy as the system's internal energy, $E(t) = U(\bm{x}(t),t)$, one can derive the first law of thermodynamics
\begin{eqnarray}
    \dot{E} (t)
    = \dot{W}(t) - \dot{Q} (t),
\end{eqnarray}
where the rate of work done by the external driving is
\begin{eqnarray}
    \dot{W}(t) = \bm{\nabla}_\lambda^{\mathsf T} U(\bm{x}(t),\bm{\lambda}(t))
    \dot{\bm \lambda} (t) + \bm{f}^{\mathsf T}_\mathrm{nc}(\bm{x}(t),t) \circ \dot{\bm x}(t)
\end{eqnarray}
and the rate of heat dissipation into the thermal bath is
\begin{align}
      \dot{Q} (t) &\equiv \bm{f}^\mathsf{T}(\bm{x}(t),t) \circ \dot{\bm{x}} (t) \nonumber \\
      &= (\gamma \dot{\bm x}(t) - \sqrt{2\gamma T} \bm{\xi}_\mathrm{th} (t))^{\mathsf T} \circ \dot{\bm x} (t).
\end{align}
Here $\circ$ represents the Stratonovich product.

Entropy production can be defined in two equivalent ways.
The first is derived from the stochastic system entropy.
Along a trajectory with position $\bm{x}(t)$, the system entropy at time $t$ is defined as
\begin{equation}\label{def:sys_entropy}
    S_\mathrm{sys} (t) = - \ln P(\bm{x}(t), t).
\end{equation}
Using Eq.~\eqref{def:prob_flux_passive}, its time-derivative can be written as
\begin{align}\label{eq:time_derivative_system_entropy}
    \dot{S}_\mathrm{sys} (t) = &-\partial_t \ln P(\bm{x}(t), t)
    \nonumber \\ &- \frac{\bm{f}^{\mathsf T}(\bm{x}(t),t)}{T} \circ \dot{\bm x}(t) + \frac{\gamma}{T} \bm{V}^{\mathsf T}(\bm{x}(t),t) \circ \dot{\bm x}(t),
\end{align}
where $\bm{V} (\bm{x},t) \equiv \bm{J}(\bm{x},t)/P(\bm{x},t)$ is the local mean velocity.
The second term is the negative entropy flow into the thermal bath,
\begin{equation}
    \dot{S}_\mathrm{med} (t) = \frac{\dot{Q} (t)}{T}.
\end{equation}
Consequently, the total entropy production rate is naturally defined by
\begin{align}\label{def:S_pas}
    \dot{S} (t) &= \dot{S}_\mathrm{sys} (t) + \dot{S}_\mathrm{med} (t) \nonumber \\& = - \partial_t \ln P(\bm{x}(t),t)
    + \frac{\gamma}{T} \bm{V}^{\mathsf T} (\bm{x} (t),t)\circ \dot{\bm{x}}(t).
\end{align}

The second definition compares the probability of a trajectory $\Gamma = \{\bm x(t)\}_{0\leq t\leq\tau}$ with that of its time-reversed conjugate $\Gamma^\dagger = \{\bm x(\tau-t)\}_{0\leq t\leq\tau}$ in the backward process under the time-reversed protocol $\bm{\lambda} (\tau - t)$. 
With the initial distribution of the backward process assigned to the final state of the original dynamics, the trajectory irreversibility is defined by
\begin{equation}\label{def:R_pas}
    R (\tau) \equiv \ln \frac{\mathcal{P}_\mathrm{F} [\Gamma]}{\mathcal{P}_\mathrm{B} [\Gamma^\dagger]},
\end{equation}
where $\mathcal{P}_\mathrm{F} [\Gamma]$ and $\mathcal{P}_\mathrm{B}[\Gamma]$ are path probability densities of observing $\Gamma$ in the original forward and backward processes, respectively.

Using the Onsager-Machlup formula, we obtain
\begin{eqnarray}
    R (\tau) = \Delta S_\mathrm{sys}(\tau)
    + \frac{1}{T} \int_0^\tau dt \bm{f}^{\mathsf T}(\bm{x}(t),t) \circ \dot{\bm x}(t),
\end{eqnarray}
where $\Delta S_\mathrm{sys} (\tau) = S_\mathrm{sys}(\tau) - S_\mathrm{sys}(0)$.
Using Eq.~\eqref{eq:time_derivative_system_entropy}, one finds that the two definitions are identical in conventional Langevin dynamics, $\dot{R} (t) = \dot{S} (t)$.

Equations~\eqref{def:S_pas} and \eqref{def:R_pas} express the condition for vanishing entropy production in two ways.
At the stationary state, the current-based expression vanishes when $\bm{V} (\bm {x})=0$, whereas the irreversibility-based expression vanishes when detailed balance holds,
\begin{equation}\label{eq:detailed_balance}
    P_\mathrm{s}(\bm{x}) P_\mathrm{F} (\bm{y},t|\bm{x}) = P_\mathrm{s}(\bm{y}) P_\mathrm{B} (\bm{x},t|\bm{y})
\end{equation}
for all $\bm{x}$, $\bm{y}$, and $t$, where $P_\mathrm{F} (\bm{y},t|\bm{x})$ and $P_\mathrm{B} (\bm{y},t|\bm{x})$ are the transition propagators with respect to the forward and backward processes, respectively.
Because these conditions are equivalent for conventional Langevin dynamics, detailed balance implies the absence of stationary probability current.

The equivalence also holds for ensemble averages. The mean current-based entropy production follows from the identity
\begin{equation}\label{rel:local_mean_vel}
    \langle \bm{\phi}^{\mathsf T} (\bm{x}(t),t) \circ \dot{\bm x}(t) \rangle = \langle \bm{\phi}^{\mathsf T} (\bm{x} (t) ,t) \bm{V} (\bm{x}(t),t) \rangle
\end{equation}
for an arbitrary vector field $\bm{\phi}(\bm{x},t)$.
This relation yields
\begin{equation}
    \langle \dot{S}(t) \rangle = \frac{\gamma}{T} \langle |\bm{V} (\bm{x},t) |^2 \rangle \geq 0,
\end{equation}
where the equality holds again when $\bm{V}(\bm{x},t)=0$.
The mean irreversibility-based entropy production is
\begin{equation}\label{eq:ave_R_KLdiv}
    \langle R(\tau) \rangle
    = \int \mathcal{D}\Gamma \mathcal{P}_\mathrm{F} [\Gamma] \ln \frac{\mathcal{P}_\mathrm{F}[\Gamma]}{\mathcal{P}_\mathrm{B}[\Gamma^\dagger]}
    = D ( \mathcal{P}_\mathrm{F}[\Gamma] \Vert \mathcal{P}_\mathrm{B}[\Gamma^\dagger] ) \geq 0,
\end{equation}
where $D ( \mathcal{P}[\Gamma] \Vert \mathcal{P}[\Gamma^\dagger] )$ is the Kullback--Leibler divergence of $\mathcal{P}[\Gamma]$ from $\mathcal{P}[\Gamma^\dagger]$. This mean vanishes if and only if the forward and reversed path probabilities coincide. For time-independent dynamics in a stationary ensemble, this is equivalent to detailed balance.

For thermal overdamped dynamics, detailed balance and vanishing stationary probability current therefore characterize the same equilibrium state. Both definitions measure the same aspect of nonequilibrium dynamics, and their nonnegative means give the uniquely defined second law.

\section{Entropy production in active L\'evy dynamics}
\label{sec:model}

\subsection{Active dynamics with L\'evy noise}

We now turn to the system coupled simultaneously to an equilibrium thermal bath and a nonequilibrium active reservoir.
The particle position $\bm{x}(t)$ evolves according to
\begin{equation}
    \dot{\bm{x}}(t)
    =
    \frac{1}{\gamma} {\bm f}(\bm{x}(t),t)
    +
    \sqrt{\frac{2T}{\gamma}} \bm{\xi}_{\rm th}(t)
    +
    \bm{\xi}_{\rm act}(t),
    \label{eq:langevin}
\end{equation}
where
$\bm{\xi}_{\rm act}(t)$ is the noise generated by the active reservoir.
We represent the active noise by L\'evy white noise characterized by a time-dependent L\'evy measure $\nu(d\bm z,t)$. We write $d\bm L_t=\bm\xi_{\rm act}(t)\,dt$ for the increment of the underlying additive pure-jump process. The L\'evy measure specifies the rate of jumps of amplitude $\bm z$ at time $t$.
Here we focus on finite-activity processes for simplicity. We write $\nu(d\bm z,t)=r(\bm z,t)d\bm z$, where $r(\bm z,t)$ is the L\'evy density and the jump rate is then $\Lambda(t)=\int d\bm z\,r(\bm z,t)$. The formalism can also be extended to infinite-activity L\'evy processes by introducing a cutoff for small jumps and taking the limit as the cutoff vanishes.

The probability density evolution can be written in continuity equation form~\cite{huang2024probability,huang2026vy} 
\begin{equation}
    \partial_t P(\bm{x},t)
    =
    -\bm{\nabla}^{\mathsf T} \bm{\mathcal J}(\bm{x},t),
    \label{eq:lfpe}
\end{equation}
where the total probability current is defined by
\begin{eqnarray}
    \bm{\mathcal J}(\bm{x},t) = \bm{J} (\bm{x},t) + \bm{J}_\mathrm{act} (\bm{x},t)
\end{eqnarray}
and
\begin{equation}
    \bm{J}_\mathrm{act} (\bm{x},t)
    \equiv
    \int_0^1 d\theta
    \int \nu(d\bm{z},t)\,
    \bm{z}
    P(\bm{x}-\theta\bm{z},t).
    \label{eq:levy_score}
\end{equation}
The current $\bm{J} (\bm{x},t)$ defined in Eq.~\eqref{def:prob_flux_passive} is the drift--diffusion contribution to the probability current, whereas $\bm{J}_\mathrm{act} (\bm{x},t)$ is the active-jump contribution.
Similarly, the total local mean velocity is
\begin{equation}
    \bm{\mathcal V}(\bm{x},t)
    =
    \bm{V}(\bm{x},t)
    +
    \bm{V}_\mathrm{act}(\bm{x},t),
    \label{eq:velocity}
\end{equation}
where $\bm{V}_\mathrm{act}(\bm{x},t) = \bm{J}_\mathrm{act} (\bm{x},t) /P(\bm{x},t)$.

We again take the potential energy as the internal energy. Its change along a trajectory gives the first law
\begin{eqnarray}\label{rel:first_law_act}
    \dot{E} (t) = \dot{W} (t) - \dot{\mathcal Q} (t),
\end{eqnarray}
where
\begin{equation}
    \dot{W} (t)
    \equiv
    \bm\nabla_\lambda^{\mathsf T}U(\bm x(t),\bm\lambda(t))\dot{\bm\lambda}(t)
    +
    \bm f_\mathrm{nc}^{\mathsf T}(\bm{x}(t),t) \diamond\dot{\bm x}(t),
    \label{eq:work_def}
\end{equation}
and
\begin{equation}\label{eq:heat_definitions}
    d\mathcal Q(t)\equiv\bm f^{\mathsf T}(\bm x(t),t)\diamond d\bm x(t).
\end{equation}
Here \(\diamond\) denotes the Marcus product~\cite{marcus1981modeling}. It preserves the ordinary chain rule across jumps and reduces to the Stratonovich product for continuous motion.
$W(t)$ retains the same interpretation as in the conventional case.
However, $\mathcal{Q}(t)$ contains an additional contribution associated with the energy transfer mediated by the active jumps.
Because the active reservoir is out of equilibrium, this contribution is not thermodynamic heat in the conventional sense~\cite{holubec2020active,fodor2021active}.
For brevity, we nevertheless refer to $\mathcal{Q}(t)$ as the active heat.

\subsection{Generalized entropy productions}
\label{sec:entropy_production}

The stochastic system entropy retains the definition in Eq.~\eqref{def:sys_entropy}.
We first recall the generalized current-based entropy production introduced in Ref.~\cite{huang2026entropy}. Its expression can be obtained through the same procedure as in the conventional case.
The total time derivative of the system entropy yields
\begin{align}
    \dot{S}_\mathrm{sys} (t)
    = &- \partial_t \ln P(\bm{x}(t),t) + \frac{\gamma}{T} \bm{\mathcal V}^{\mathsf T}(\bm{x}(t),t) \diamond \dot{\bm x}(t) \nonumber \\
    &- \frac{\dot{\mathcal Q}(t)}{T} - \frac{\gamma}{T} \bm{V}_\mathrm{act}^{\mathsf T}(\bm{x}(t),t) \diamond \dot{\bm x}(t).
\end{align}
The third term is the negative Clausius-form medium contribution,
\begin{equation}\label{def:S_med_act}
    \dot{\mathcal S}_\mathrm{med}(t) \equiv \frac{\dot{\mathcal Q}(t)}{T}
\end{equation}
and the last term is the negative active correction,
\begin{eqnarray}
    \dot{\mathcal S}_\mathrm{act}(t) \equiv \frac{\gamma}{T} \bm{V}_\mathrm{act}^{\mathsf T}(\bm{x}(t),t) \diamond \dot{\bm x}(t).
\end{eqnarray}
Accordingly, the current-based total entropy production rate is
\begin{align}
    \dot{\mathcal S}(t)
    &= \dot{S}_\mathrm{sys}(t) + \dot{\mathcal S}_\mathrm{med}(t) + \dot{\mathcal S}_\mathrm{act}(t)
    \nonumber \\
    &=
    - \partial_t \ln P (\bm{x}(t),t)
    +
    \frac{\gamma}{T} \bm{\mathcal V}^{\mathsf T}(\bm{x}(t),t)
    \diamond\dot{\bm{x}}(t).
    \label{eq:stot_trajectory}
\end{align}

To obtain the path irreversibility, we decompose a sample path into a piecewise-continuous part $\Gamma_\mathrm{C}$ and a discrete jump part $\Gamma_\mathrm{J}$.
The path probability is then written as
\begin{equation}
    \mathcal{P} [\Gamma] = \mathcal{P} [\Gamma_\mathrm{C}|\Gamma_\mathrm{J}] \mathcal{P}[\Gamma_\mathrm{J}].
\end{equation}
In the backward process with active jump noise, not only the time-reversed protocol, but also the time-reversed jump statistics, $r^{\dagger}(\bm z,t)=r(\bm z,\tau-t)$ and $\Lambda^{\dagger}(t)=\Lambda(\tau-t)$, are used. Conditioning on the jump sequence gives (Appendix~\ref{app:pathintegral})
\begin{equation}\label{eq:log_ratio_pathP_conditional}
    \ln \frac{\mathcal{P}_\mathrm{F}[\Gamma_\mathrm{C}|\Gamma_\mathrm{J}]}{\mathcal{P}_\mathrm{B}[\Gamma^\dagger_\mathrm{C}|\Gamma^\dagger_\mathrm{J}]}
    =
    \Delta S_\mathrm{sys} (\tau) + \frac{1}{T} \int_0^\tau dt \bm{f}^{\mathsf T} (\bm{x}(t),t) \circ \dot{\bm x}_\mathrm{C}(t),
\end{equation}
where $\dot{\bm x}_\mathrm{C} (t) \equiv \dot{\bm x}(t) - \bm{\xi}_\mathrm{act} (t)$, and
\begin{equation}\label{eq:log_ratio_pathP_discrete}
    \ln \frac{\mathcal{P}_\mathrm{F}[\Gamma_\mathrm{J}]}{\mathcal{P}_\mathrm{B}[\Gamma^\dagger_\mathrm{J}]} 
    = \sum_{t_k \leq \tau} \ln \frac{r(\bm z_k,t_k)}{r(-\bm z_k,t_k)},
\end{equation}
where $\bm z_k=\bm x(t_k)-\bm x(t_k^-)$ is the amplitude of the $k$th jump. Combining the two contributions gives the trajectory irreversibility
\begin{align}
    \mathcal{R} (\tau) &\equiv \ln \frac{\mathcal{P}_\mathrm{F}[\Gamma_\mathrm{C}|\Gamma_\mathrm{J}]}{\mathcal{P}_\mathrm{B}[\Gamma^\dagger_\mathrm{C}|\Gamma^\dagger_\mathrm{J}]}
    + \ln \frac{\mathcal{P}_\mathrm{F}[\Gamma_\mathrm{J}]}{\mathcal{P}_\mathrm{B}[\Gamma^\dagger_\mathrm{J}]} \nonumber \\
    &= \Delta S_\mathrm{sys} (\tau)
    + \mathcal{S}_\mathrm{med} (\tau) + \mathcal{R}_\mathrm{act} (\tau),\label{eq:R_decomposition}
\end{align}
where the irreversibility-based entropy production correction is
\begin{align}
    \mathcal{R}_\mathrm{act} (\tau) = &-\frac{1}{T} \int_0^\tau dt
    \bm{f}^{\mathsf T}(\bm{x}(t),t) \diamond \bm{\xi}_\mathrm{act} (t) \nonumber \\
    &+ \sum_{t_k \leq \tau} \ln \frac{r(\bm z_k,t_k)}{r(-\bm z_k,t_k)}.
\end{align}
Unlike in conventional Langevin dynamics, the current-based and irreversibility-based entropy productions no longer coincide and have different vanishing conditions.
At a steady state, the current-based entropy production vanishes when $\bm{\mathcal V}(\bm{x}) = 0$,
whereas the irreversibility-based entropy production vanishes when detailed balance in Eq.~\eqref{eq:detailed_balance} holds.
To make this distinction explicit, we consider the infinitesimal propagator with time-independent protocol and jump statistics
\begin{align}
    P (\bm{y}, dt |\bm{x})
    \approx &\left( 1 - \Lambda dt \right) \delta(\bm{y} - \bm{x})  + r(\bm{y} - \bm{x})dt \nonumber \\
    &- \frac{1}{\gamma} \bm{\nabla}_y^{\mathsf T}\left( \bm{f} (\bm{x}) - T \bm{\nabla}_y \right)  \delta(\bm{y}-\bm{x}) dt,
\end{align}
where $\bm{\nabla}_y$ is the gradient with respect to $\bm{y}$.
The detailed balance condition then becomes
\begin{align}
    [\bm{\nabla}_x^{\mathsf T} \bm{J}(\bm{x})] \delta(\bm{y} - \bm{x})
    + 2 \bm{J}^{\mathsf T}(\bm{x}) \bm{\nabla}_x \delta(\bm{y} - \bm{x}) &  \nonumber \\
    + P (\bm{x}) r(\bm{y} - \bm{x}) - P (\bm{y}) r(\bm{x} - \bm{y}) &= 0.
\end{align}
Thus detailed balance is satisfied when $\bm{J} (\bm{x}) = 0$ and $P (\bm{x}) r(\bm{y} - \bm{x}) - P (\bm{y}) r(\bm{x} - \bm{y})=0$.
Since the second condition implies $\bm{J}_\mathrm{act} (\bm{x}) = 0$, detailed balance gives $\bm{\mathcal J} (\bm{x}) = 0$. Therefore both entropy productions vanish under detailed balance. However, detailed balance is not a necessary condition for the current-based entropy production to vanish, because the total probability current can be zero even when detailed balance is broken.

It occurs, for example, when both $\bm{J} (\bm{x})$ and $\bm{J}_\mathrm{act} (\bm{x})$ vanish while the microscopic jump balance $P (\bm{x}) r(\bm{y} - \bm{x}) - P (\bm{y}) r(\bm{x} - \bm{y})$ is violated, or when non-vanishing $\bm{J} (\bm{x})$ and $\bm{J}_\mathrm{act} (\bm{x})$ cancel each other.
The vanishing condition for $\mathcal S$ is therefore weaker than that for $\mathcal R$. This does not impose an ordering on their mean values away from stationarity. The harmonic cycle in Sec.~\ref{sec:work_crossover} demonstrates a reversal of that ordering as the driving duration changes.

The mean current-based entropy production follows again from the extension of the identity in Eq.~\eqref{rel:local_mean_vel},
\begin{equation}\label{rel:local_mean_vel_act}
    \langle \bm{\phi}^{\mathsf T} (\bm{x}(t),t) \diamond \dot{\bm x}(t) \rangle = \langle \bm{\phi}^{\mathsf T} (\bm{x} (t) ,t) \bm{\mathcal V} (\bm{x}(t),t) \rangle.
\end{equation}
The derivation of this relation is provided in Appendix~\ref{app:ST}.
Thus, we obtain
\begin{eqnarray}\label{eq:summary_mean_S}
    \langle \dot{\mathcal S} (t) \rangle
    = \frac{\gamma}{T} \langle |\bm{\mathcal V} (\bm{x},t)|^2 \rangle \geq 0.
\end{eqnarray}
The mean rate vanishes when $\bm{\mathcal V}(\bm x,t)=0$. The nonnegativity of the mean irreversibility-based entropy production also follows from the Kullback-Leibler divergence as in Eq.~\eqref{eq:ave_R_KLdiv}.
Decomposing its change gives
\begin{align}
        \Delta S_\mathrm{sys} (\tau) = &\int_0^\tau dt \left( \partial_t s(\bm x(t),t)+ \bm{\nabla}^{\mathsf T}s(\bm x(t),t) \circ \dot{\bm x}_\mathrm{C} (t) \right) \nonumber \\
        &+ \sum_{t_k\leq\tau} (S_\mathrm{sys}(t_k) - S_\mathrm{sys}(t_k^-)),
\end{align}
where $s(\boldsymbol{x},t) = -\ln P(\boldsymbol{x},t)$.
This yields
\begin{align}\label{eq:mean_R_alt}
    \langle \dot{\mathcal R}(t) \rangle
    =  \dot{\mathcal{R}}_\mathrm{C}(t) + \dot{\mathcal{R}}_\mathrm{J}(t),
\end{align}
where
\begin{align}\label{eq:mean_R_alt_continuous}
    \dot{\mathcal{R}}_\mathrm{C}(t)
    \equiv \frac{\gamma}{T}\langle |\bm{V} (\bm{x},t)|^2 \rangle,
\end{align}
and
\begin{align}\label{eq:mean_R_alt_jump}
    \dot{\mathcal R}_\mathrm{J}(t)\equiv{}&
    \int d\bm{x}\int d\bm{y}\,r(\bm{y}-\bm{x},t) P(\bm{x},t)\nonumber\\
    &\times\ln\frac{r(\bm{y}-\bm{x},t)P(\bm{x},t)}{r(\bm{x}-\bm{y},t)P(\bm{y},t)}.
\end{align}
Therefore, the mean irreversibility-based entropy production rate vanishes when $\bm J(\bm x,t)=0$ and $P(\bm x,t)r(\bm y-\bm x,t)=P(\bm y,t)r(\bm x-\bm y,t)$.
Each definition reflects a different aspect of nonequilibrium behavior.
$\mathcal R$ quantifies path irreversibility, whereas the mean rate of $\mathcal S$ measures the mean square of the total local mean velocity. A zero total current can conceal opposing drift--diffusion and active-jump contributions.

For example, we consider a one-dimensional system with a time-independent confining potential and symmetric jumps. At the steady state, the probability current vanishes, resulting in $\langle \mathcal{S}(t) \rangle=0$.
However, the irreversibility-based active correction becomes related to the internal energy changes induced by active jumps,
\begin{eqnarray}
    \langle \mathcal{R}_\mathrm{act} (t)  \rangle
    = \frac{1}{T} \left \langle \sum_{t_j \leq t} \Delta U_\mathrm{jump}(t_j) \right \rangle,
\end{eqnarray}
where $\Delta U_\mathrm{jump}(t_j)=U(x(t_j))-U(x(t_j^-))$.  Here we used the Marcus chain rule,
\begin{equation}
\int_0^t \partial_x U(x(s))\diamond dL_s
=\sum_{t_j\leq t}\Delta U_\mathrm{jump}(t_j).
\label{eq:example_jump_energy_identity}
\end{equation}
In general, this energy supplied by active jumps does not vanish. Thus it certifies that the irreversibility-based entropy production can survive even when the probability current vanishes.

\subsection{Excess--housekeeping decompositions}

The entropy production is often decomposed into two contributions~\cite{hatano2001steady,esposito2010three,van2010three}: the excess entropy production arising when the system is away from a stationary state and the housekeeping entropy production arising from the intrinsic breaking of detailed balance in the dynamics.

In traditional stochastic thermodynamics, these entropy production components are defined using dual dynamics characterized by a propagator $P^\ddagger(\boldsymbol{y},t+dt|\boldsymbol{x},t)$ satisfying
\begin{equation}
    P^\ddagger(\boldsymbol{y},t+dt|\boldsymbol{x},t) P_\mathrm{s} (\boldsymbol{x},{\boldsymbol{\alpha}(t)}) = P(\boldsymbol{x},t+dt|\boldsymbol{y},t) P_\mathrm{s} (\boldsymbol{y},{\boldsymbol{\alpha}(t)}),
\end{equation}
where $\bm\alpha(t)$ denotes collective control parameters including the protocol and the jump statistics and $P_\mathrm{s}(\boldsymbol{x},\boldsymbol{\alpha}(t))$ is the instantaneous stationary distribution of the original process obtained by fixing the control parameters at $\bm\alpha(t)$. As derived in Appendix~\ref{app:dual_excess}, the dual dynamics is described by the modified force
\begin{equation}
\boldsymbol{f}^\ddagger(\boldsymbol{x},t)
=-\boldsymbol{f}(\boldsymbol{x},t)
+2T\boldsymbol{\nabla}\ln P_\mathrm{s}(\boldsymbol{x},{\boldsymbol{\alpha}(t)})
\end{equation}
and the modified jump density
\begin{eqnarray}
    r^\ddagger (\boldsymbol{x}, \boldsymbol{z},t)
    = r(-\boldsymbol{z},t) \frac{P_\mathrm{s}(\boldsymbol{x}+\boldsymbol{z},{\boldsymbol{\alpha}(t)})}{P_\mathrm{s}(\boldsymbol{x},{\boldsymbol{\alpha}(t)})}.
\end{eqnarray}
The excess and housekeeping entropy productions are then defined as
\begin{equation}
\mathcal{R}_\mathrm{ex}[\Gamma]
=\ln\frac{\mathcal{P}_\mathrm{F}[\Gamma]}{\mathcal{P}^\ddagger_\mathrm{B}[\Gamma^\dagger]}
\quad \textrm{and} \quad
\mathcal{R}_\mathrm{hk}[\Gamma]
=\ln\frac{\mathcal{P}_\mathrm{F}[\Gamma]}{\mathcal{P}^\ddagger_\mathrm{F}[\Gamma]},
\end{equation}
respectively.

The property of dual dynamics yields
\begin{equation}
    \frac{P_\mathrm{s} (\boldsymbol{x},{\boldsymbol{\alpha}(t)})}{P_\mathrm{s} (\boldsymbol{y},{\boldsymbol{\alpha}(t)})} = \frac{P(\boldsymbol{x},t+dt|\boldsymbol{y},t)} {P^\ddagger(\boldsymbol{y},t+dt|\boldsymbol{x},t)}= \frac{P^\ddagger(\boldsymbol{x},t+dt|\boldsymbol{y},t)}{P(\boldsymbol{y},t+dt|\boldsymbol{x},t)}.
\end{equation}
Applying this relation successively, we have
\begin{equation}
    \frac{\mathcal{P}_\mathrm{F}[\Gamma]}{\mathcal{P}^\ddagger_\mathrm{B}[\Gamma^\dagger]}
    = \frac{\mathcal{P}^\ddagger_\mathrm{F}[\Gamma]}{\mathcal{P}_\mathrm{B}[\Gamma^\dagger]}.
\end{equation}
Thus the sum of the excess and housekeeping entropy productions equals the irreversibility-based entropy production:
\begin{eqnarray}\label{eq:summary_R_decomposition}
    \mathcal{R}[\Gamma] = \mathcal{R}_\mathrm{ex}[\Gamma] + \mathcal{R}_\mathrm{hk}[\Gamma].
\end{eqnarray}
The explicit forms of excess and housekeeping entropy productions can be written as (see Appendix~\ref{app:dual_excess})
\begin{eqnarray}\label{eq:R_ex_explicit}
    \mathcal{R}_\mathrm{ex}(\tau) = \Delta S_\mathrm{sys}(\tau) + \mathcal{R}_\mathrm{em}(\tau)
\end{eqnarray}
and
\begin{equation}
\mathcal{R}_\mathrm{hk}(\tau)
=\mathcal{S}_\mathrm{med}(\tau)+\mathcal{R}_\mathrm{act}(\tau)-\mathcal{R}_\mathrm{em}(\tau),
\label{eq:R_hk_explicit}
\end{equation}

where the excess medium entropy production is
\begin{equation}
    \mathcal{R}_\mathrm{em}(\tau)=\int_0^\tau \boldsymbol{\nabla}^\mathsf{T} \ln P_\mathrm{s}(\boldsymbol{x}(t),\boldsymbol{\alpha}(t)) \diamond  d\boldsymbol{x}(t).
\end{equation}
The average of each entropy production component is also non-negative,
\begin{eqnarray}
    \langle \mathcal{R}_\mathrm{ex} (\tau) \rangle \geq 0,\qquad
    \langle \mathcal{R}_\mathrm{hk} (\tau) \rangle \geq 0,
\end{eqnarray}
because each mean can be written as a Kullback--Leibler divergence.

Another way to separate excess and housekeeping contributions is to construct an orthogonal decomposition of the current-based entropy production.
By extending the orthogonal decomposition formalism~\cite{dechant2022geometric,dechant2022coupling}, we obtain a generalized Hatano--Sasa decomposition of the local mean velocity (see Appendix~\ref{app:orthogonal_excess}). The generalized excess mean velocity is
\begin{align}
\bm{\mathcal V}_{\rm ex} (\boldsymbol{x},t)
=-\frac{T}{\gamma}
\frac{\boldsymbol{\nabla}(g(\boldsymbol{x},t) + g_\mathrm{act}(\boldsymbol{x},t))}{g(\boldsymbol{x},t)}
\label{eq:orthogonal_excess_velocity_main}
\end{align}
and the generalized housekeeping mean velocity $\bm{\mathcal V}_{\rm hk} (\boldsymbol{x},t)= \bm{\mathcal V}(\boldsymbol{x},t)-\bm{\mathcal V}_{\rm ex}(\boldsymbol{x},t)$, where
\begin{equation}
    g(\boldsymbol{x},t) = \frac{P(\boldsymbol{x},t)}{P_\mathrm{s} (\boldsymbol{x},\boldsymbol{\alpha}(t))}
\end{equation}
and the auxiliary function $g_\mathrm{act} (\boldsymbol{x},t)$ is determined by a condition
\begin{equation}
    \boldsymbol{\nabla}^\mathsf{T} (P_\mathrm{s} (\boldsymbol{x},\boldsymbol{\alpha}(t)) \boldsymbol{\mathcal{V}}_\mathrm{hk}(\boldsymbol{x},t)) = 0
\end{equation}
and the appropriate boundary conditions for the local mean velocity.

The two local mean velocities are orthogonal, $\langle \boldsymbol{\mathcal{V}}_\mathrm{ex}^\mathsf{T}(\boldsymbol{x},t) \boldsymbol{\mathcal{V}}_\mathrm{hk}(\boldsymbol{x},t) \rangle = 0$.
Therefore we obtain $\langle\dot{\mathcal S}(t)\rangle=\langle\dot{\mathcal S}_\mathrm{ex}(t)\rangle+\langle\dot{\mathcal S}_\mathrm{hk}(t)\rangle$, where
\begin{equation}
\begin{aligned}
\langle\dot{\mathcal S}_\mathrm{ex}(t)\rangle
&=\frac{\gamma}{T}\langle|\boldsymbol{\mathcal V}_\mathrm{ex}(\boldsymbol{x},t)|^2\rangle,\\
\langle\dot{\mathcal S}_\mathrm{hk}(t)\rangle
&=\frac{\gamma}{T}\langle|\boldsymbol{\mathcal V}_\mathrm{hk}(\boldsymbol{x},t)|^2\rangle.
\end{aligned}
\label{eq:orthogonal_entropy_rates_main}
\end{equation}
Interestingly, for the excess components, we can show the ordering (see Appendix~\ref{app:positive_excess_gap})
\begin{eqnarray}\label{eq:orthogonal_excess_gap_main}
    \langle \mathcal{S}_\mathrm{ex}(t) \rangle \geq \langle \mathcal{R}_\mathrm{ex}(t) \rangle.
\end{eqnarray}

\section{Generalized thermodynamic relations}
\label{sec:thermodynamic_consequences}

We now derive the extension of thermodynamic relations for each entropy production to L\'evy jump dynamics, providing various bounds on extractable work,  a lower bound on the current-based entropy production, fluctuation relations for irreversibility-based entropy production, entropic bounds, and bounds on efficiency and power in active engines.
Table~\ref{tab:thermodynamic_summary} summarizes the derived relations associated with the two entropy productions.

\begin{table*}[t]
\caption{Summary of the derived relations for current-based and irreversibility-based entropy productions. A dash indicates that no corresponding relation is derived here.}
\label{tab:thermodynamic_summary}
\centering
\small
\renewcommand{\arraystretch}{1.35}
\begin{tabular}{lcc}
\toprule
Relation & Current-based ($\mathcal S$) & Irreversibility-based ($\mathcal R$) \\
\midrule
Excess entropy production
& $\langle \dot{\mathcal S}_\mathrm{ex}\rangle
=\frac{\gamma}{T}
\langle|\bm{\mathcal V}_\mathrm{ex}|^2\rangle$
\eqref{eq:orthogonal_entropy_rates_main}
& $\mathcal R_\mathrm{ex}
=\Delta S_\mathrm{sys}+\mathcal R_\mathrm{em}$
\eqref{eq:R_ex_explicit} \\
Housekeeping entropy production
& $\langle \dot{\mathcal S}_\mathrm{hk}\rangle
=\frac{\gamma}{T}
\langle|\bm{\mathcal V}_\mathrm{hk}|^2\rangle$
\eqref{eq:orthogonal_entropy_rates_main}
& $\mathcal R_\mathrm{hk}
=\mathcal S_\mathrm{med}+\mathcal R_\mathrm{act}
-\mathcal R_\mathrm{em}$
\eqref{eq:R_hk_explicit} \\
Second-law work bound & $-\langle W\rangle\leq-\Delta F_\mathrm{neq}+T\langle\mathcal S_\mathrm{act}\rangle$ \eqref{eq:summary_total_work} & $-\langle W\rangle\leq-\Delta F_\mathrm{neq}+T\langle\mathcal R_\mathrm{act}\rangle$ \eqref{eq:summary_total_work} \\
Protocol work bound & --- & $-\langle W_\mathrm{prot}\rangle\leq-\Delta F_\mathrm{neq}+T\mathcal I$ \eqref{eq:summary_protocol_bound} \\
Lower bound with moment constraints  & $\langle\dot{\mathcal S}\rangle\geq\langle\dot{\mathcal S}_{2^\ast}\rangle$ \eqref{eq:moment_decomposition_main} & --- \\
Generalized Crooks relation & --- & $P_\mathrm F(\mathcal W)/P_\mathrm B(-\mathcal W)=e^{\beta(\mathcal W-\Delta F)}$ \eqref{eq:summary_crooks} \\
Generalized Jarzynski equality & --- & $\langle e^{-\beta\mathcal W}\rangle=e^{-\beta\Delta F}$ \eqref{eq:summary_jarzynski} \\
Entropic bound & $\langle\dot\Phi\rangle^2\leq\chi_\phi\langle\dot{\mathcal S}\rangle$ \eqref{eq:summary_entropic_S} & $\langle\dot\Phi\rangle^2\leq(\chi_\phi+\psi_\phi)\langle\dot{\mathcal R}\rangle$ \eqref{eq:summary_entropic_R} \\
Efficiency bound & $\eta_\mathrm{act}\leq\eta_{\mathcal S}$ \eqref{eq:summary_efficiency} & $\eta_\mathrm{act}\leq\eta_{\mathcal R}$ \eqref{eq:summary_efficiency} \\
Power--efficiency trade-off & $\mathsf P\leq(\bar\chi_\mathrm h/T_\mathrm c)\eta_\mathrm{act}(\eta_{\mathcal S}-\eta_\mathrm{act})$ \eqref{eq:summary_power} & $\mathsf P\leq((\bar\chi_\mathrm h+\bar\psi_\mathrm h)/T_\mathrm c)\eta_\mathrm{act}(\eta_{\mathcal R}-\eta_\mathrm{act})$ \eqref{eq:summary_power} \\
\bottomrule
\end{tabular}
\end{table*}

\subsection{Second laws and work bounds}

First, we have two generalized second laws,
\begin{eqnarray}\label{eq:summary_second_laws}
    \langle \mathcal{S} (t) \rangle \geq 0 \,\,
    \textrm{and} \,\,
    \langle \mathcal{R} (t) \rangle \geq 0.
\end{eqnarray}
These relations provide bounds on the extracted work. Using their decompositions in Eqs.~\eqref{eq:stot_trajectory} and \eqref{eq:R_decomposition} and the first law, we obtain
\begin{align}
        - \langle W (t) \rangle = - \Delta F_\mathrm{neq}(t) + T \langle \mathcal{S}_\mathrm{act} (t) \rangle - T \langle \mathcal{S}(t) \rangle, \label{eq:work_eq_EPS}\\
        - \langle W (t) \rangle = - \Delta F_\mathrm{neq}(t) + T \langle \mathcal{R}_\mathrm{act} (t) \rangle - T \langle \mathcal{R}(t) \rangle, \label{eq:work_eq_EPR}
\end{align}
where $F_\mathrm{neq} (t) \equiv \langle E (t) -T S_\mathrm{sys} (t) \rangle$ and $\Delta F_\mathrm{neq}(t)=F_\mathrm{neq}(t)-F_\mathrm{neq}(0)$.
Using the nonnegativity of the respective total entropy productions gives
\begin{align}\label{eq:summary_total_work}
    -\langle W(t)\rangle &\leq -\Delta F_\mathrm{neq}(t) +T\min[\langle\mathcal S_\mathrm{act}(t)\rangle,\langle\mathcal R_\mathrm{act}(t)\rangle].
\end{align}
If both the initial and final states are equilibrium Boltzmann distributions, this inequality becomes
\begin{eqnarray}
    -\langle W(t) \rangle \leq - \Delta F(t)+  T \min[\langle \mathcal{S}_\mathrm{act}(t) \rangle, \langle  \mathcal{R}_\mathrm{act}(t) \rangle],
\label{eq:equilibrium_work_bound}
\end{eqnarray}
where $F(t)$ is the Helmholtz free energy and $\Delta F(t)=F(t)-F(0)$.
We refer to those work bounds obtained from $\langle\mathcal S(t)\rangle\geq0$ and $\langle\mathcal R(t)\rangle\geq0$ as the current-based and irreversibility-based work bounds, respectively.
A necessary condition for active noise to enhance work extraction beyond the passive bound $-\Delta F_\mathrm{neq}(t)$ is therefore that both mean active corrections must be positive.

The mean active correction rates are
\begin{equation}
    \langle \dot{\mathcal S}_\mathrm{act} (t) \rangle
    = \frac{\gamma}{T} \langle \bm{\mathcal V}^{\mathsf T}(\bm{x},t) \bm{V}_\mathrm{act}(\bm{x},t)\rangle
\end{equation}
and
\begin{align}
    \langle \dot{\mathcal R}_\mathrm{act} (t) \rangle
    = &-\frac{1}{T} \langle \bm{f}^{\mathsf T}(\bm{x},t) \bm{V}_\mathrm{act}(\bm{x},t)\rangle  \nonumber \\&+ \int d\bm{z}\,r(\bm{z},t)\ln\frac{r(\bm{z},t)}{r(-\bm{z},t)}.
\end{align}
The additional extractable work arising from active jumps is not merely given by the energy supplied by active noise.
The alignment of the active-jump contribution to the local mean velocity $\boldsymbol{V}_\mathrm{act}(\boldsymbol{x},t)$ with either $\boldsymbol{\mathcal V}(\boldsymbol{x},t)$ or $-\boldsymbol{f}(\boldsymbol{x},t)$ therefore matters.
For symmetric jump statistics, even if a large amount of energy is supplied by the active reservoir, work extraction cannot exceed the passive bound if $\boldsymbol{V}_\mathrm{act}(\boldsymbol{x},t)$ is orthogonal to either $\boldsymbol{\mathcal V}(\boldsymbol{x},t)$ or $\boldsymbol{f}(\boldsymbol{x},t)$.

We will show later that there is no universal ordering between $\langle \mathcal{S}_\mathrm{act}(t) \rangle$ and $\langle \mathcal{R}_\mathrm{act}(t) \rangle$, and that both bounds are attainable. Equations~\eqref{eq:work_eq_EPS} and \eqref{eq:work_eq_EPR} also show that a tighter bound can be obtained from a positive lower bound on the entropy production. One approach is to use its decomposition into two nonnegative contributions. Another is to derive generalized thermodynamic relations that provide a lower bound on the entropy production.
In the following sections, we use the excess and housekeeping decompositions and a  lower bound with constraints on position moments to obtain tighter bounds on work extraction.

\subsection{Bounds from excess entropy production}
\label{sec:excess_comparison}

We first derive a tighter bound on work using the irreversibility-based excess entropy production. Since the mean excess entropy production is non-negative, using $\langle\mathcal{R}(t)\rangle\geq\langle\mathcal{R}_\mathrm{hk}(t)\rangle$ in Eq.~\eqref{eq:work_eq_EPR} gives
\begin{eqnarray}\label{eq:work_bound_irr}
    -\langle W(t) \rangle \leq - \Delta F_\mathrm{neq}(t) + T  (\langle \mathcal{R}_\mathrm{act} (t) - \mathcal{R}_\mathrm{hk}(t) \rangle).
\end{eqnarray}
Using Eq.~\eqref{eq:R_hk_explicit}, the difference $\langle\mathcal R_\mathrm{act}(t)-\mathcal R_\mathrm{hk}(t)\rangle$ can be written as $\langle\mathcal R_\mathrm{em}(t)-\beta\mathcal Q(t)\rangle$. Applying Eqs.~\eqref{eq:force_decomposition} and \eqref{eq:heat_definitions}, we obtain
\begin{equation}
\begin{aligned}
&\langle\mathcal R_\mathrm{em}(t)-\beta\mathcal Q(t)\rangle\\
&\quad=\mathcal I(t)-\beta\left\langle\int_0^t ds\,
\boldsymbol f_\mathrm{nc}^{\mathsf T}(\boldsymbol x(s),s)
\diamond\dot{\boldsymbol x}(s)\right\rangle,
\end{aligned}
\end{equation}
where
\begin{equation}
\mathcal I(t)=\int_0^t ds\int d\boldsymbol x\,
(\partial_sP(\boldsymbol x,s))\ln\frac{P_\mathrm{s}(\boldsymbol x,\boldsymbol{\alpha}(s))}{P_\mathrm{eq}(\boldsymbol x,\boldsymbol\lambda(s))},
\label{eq:excess_correction_main}
\end{equation}
and $P_\mathrm{eq}(\boldsymbol{x},\boldsymbol{\lambda})$ is the normalized equilibrium Boltzmann distribution corresponding to $U(\boldsymbol{x},\boldsymbol{\lambda})$. Since the total work is the sum of protocol work and nonconservative work, the latter cancels from both sides of the bound, giving
\begin{equation}\label{eq:summary_protocol_bound}
    -\langle W_\mathrm{prot}(t) \rangle \leq - \Delta F_\mathrm{neq}(t) + T  \mathcal{I} (t),
\end{equation}
where the protocol work, or Jarzynski work, is
\begin{equation}
W_\mathrm{prot}(t)=\int_0^t ds\,
\boldsymbol\nabla_\lambda^{\mathsf T}U(\boldsymbol x(s),\boldsymbol\lambda(s))\dot{\boldsymbol\lambda}(s).
\end{equation}
For cyclic isothermal processes, this bound on the protocol
work recovers the result originally derived for discrete-state
Markov jump processes in Ref.~\cite{datta2022second}, which has been recently applied to continuous-state systems
\cite{liu2026cyclic,majumdar2026poisson}.

We note that the current-based entropy production satisfies $\langle \mathcal{S}(t) \rangle \geq \langle \mathcal{R}_\mathrm{ex} (t) \rangle$.
Along with $\langle \mathcal{R}(t) \rangle \ge \langle \mathcal{R}_\mathrm{ex}(t) \rangle$, we obtain
\begin{equation}
\begin{aligned}
&\mathcal I(t)-\beta\left\langle\int_0^t ds\,
\boldsymbol f_\mathrm{nc}^{\mathsf T}(\boldsymbol x(s),s)
\diamond\dot{\boldsymbol x}(s)\right\rangle\\
&\quad\leq\min[\langle\mathcal S_\mathrm{act}(t)\rangle,
\langle\mathcal R_\mathrm{act}(t)\rangle].
\end{aligned}
\end{equation}
If the system has only a conservative force, so $\langle W_\mathrm{prot}(t)\rangle=\langle W(t)\rangle$, the excess work bound is no looser than either total-entropy work bound. We then obtain the ordering
\begin{align}
        -\langle W(t) \rangle &\leq - \Delta F_\mathrm{neq}(t) + T  \mathcal{I} (t) \nonumber \\
    &\leq - \Delta F_\mathrm{neq}(t) + T \min [\langle \mathcal{S}_\mathrm{act} (t) \rangle, \langle \mathcal{R}_\mathrm{act} (t) \rangle].
\label{eq:excess_hierarchy_main}
\end{align}

Using $\langle\mathcal S(t)\rangle\geq\langle\mathcal S_\mathrm{hk}(t)\rangle$, we also derive a similar inequality
\begin{eqnarray}\label{eq:orthogonal_excess_work_main}
    - \langle W(t) \rangle \leq - \Delta F_\mathrm{neq}(t) + T (\langle \mathcal{S}_\mathrm{act}(t) - \mathcal{S}_\mathrm{hk}(t) \rangle).
\end{eqnarray}
However, this bound is no tighter than its irreversibility-based counterpart in Eq.~\eqref{eq:work_bound_irr}, because
\begin{align}
    &\langle \mathcal{S}_\mathrm{act}(t) - \mathcal{S}_\mathrm{hk}(t) \rangle - \langle \mathcal{R}_\mathrm{act}(t) - \mathcal{R}_\mathrm{hk}(t) \rangle \nonumber \\
    &= \langle \mathcal{S}_\mathrm{ex}(t) \rangle - \langle \mathcal{R}_\mathrm{ex}(t) \rangle \geq 0.
\end{align}
Thus, for systems with only conservative forces, we have the ordering
\begin{align}
        -\langle W(t) \rangle &\leq - \Delta F_\mathrm{neq}(t) + T  \mathcal{I} (t) \nonumber \\
        &\leq - \Delta F_\mathrm{neq}(t) + T (\langle \mathcal{S}_\mathrm{act} (t) \rangle - \langle \mathcal{S}_\mathrm{hk} (t) \rangle ) \nonumber \\
    &\leq - \Delta F_\mathrm{neq}(t) + T \langle \mathcal{S}_\mathrm{act} (t) \rangle.
\end{align}
\subsection{Bounds under moment constraints}
\label{sec:moment_decomposition}

To obtain another tighter bound, we extend the lower bound obtained in Ref.~\cite{singh2024inferring} to L\'evy-jump dynamics. The key idea is to find the minimum mean square of the local mean velocity under moment constraints. We denote the mean and covariance of the dynamical variable by $\boldsymbol m(t)=\langle\boldsymbol x(t)\rangle$ and $\mathbf C(t)=\langle\delta\boldsymbol x(t)\delta\boldsymbol x^\mathsf T(t)\rangle$, where $\delta\boldsymbol x(t)=\boldsymbol x(t)-\boldsymbol m(t)$. Their time derivatives can be written as
\begin{equation}
\begin{aligned}
\dot{\boldsymbol m}(t)&=\langle\boldsymbol{\mathcal V}(\boldsymbol x(t),t)\rangle,\\
\dot{\mathbf C}(t)&=\langle\boldsymbol{\mathcal V}(\boldsymbol x(t),t)\delta\boldsymbol x^\mathsf T(t)
+\delta\boldsymbol x(t)\boldsymbol{\mathcal V}^\mathsf T(\boldsymbol x(t),t)\rangle.
\end{aligned}
\end{equation}

We can then find a lower bound on the mean current-based entropy production rate by minimizing over $\boldsymbol{\mathcal V}(\boldsymbol x,t)$ at fixed $P(\boldsymbol x,t)$ under the constraint of the change of the first two moments:
\begin{equation}
\begin{aligned}
\langle\dot{\mathcal S}(t)\rangle
&=\frac{\gamma}{T}\langle|\boldsymbol{\mathcal V}(\boldsymbol x,t)|^2\rangle\\
&\geq\min_{\boldsymbol{\mathcal V}\mid\dot{\boldsymbol m},\dot{\mathbf C}}
\left\{\frac{\gamma}{T}\langle|\boldsymbol{\mathcal V}(\boldsymbol x,t)|^2\rangle\right\}.
\end{aligned}
\end{equation}
In Ref.~\cite{singh2024inferring}, the bound is obtained using methods from optimal transport theory. Here we obtain the same bound by directly minimizing the mean current-based entropy production rate with Lagrange multipliers (see Appendix~\ref{app:moment_refinements}). The resulting optimal local mean velocity is
\begin{equation}
\boldsymbol{\mathcal V}_{2^\ast}(\boldsymbol x,t)
=\dot{\boldsymbol m}(t)+\mathbf B(t)(\boldsymbol x-\boldsymbol m(t)),
\label{eq:moment_optimal_velocity_main}
\end{equation}
where the auxiliary symmetric matrix $\mathbf B(t)=\mathbf B^\mathsf T(t)$ is the solution of the Lyapunov equation
\begin{eqnarray}\label{eq:moment_velocity_nd_main}
    \mathbf{B} (t) \mathbf{C} (t) + \mathbf{C} (t) \mathbf{B} (t) = \dot{\mathbf{C}} (t).
\end{eqnarray}
Here the subscript $2^\ast$ indicates that the optimal value is obtained by constraining the rates of moments up to second order.

The optimal local mean velocity provides an orthogonal decomposition of the current-based entropy production. Since
\begin{eqnarray}
    \langle \boldsymbol{\mathcal V}_{2^\ast}^\mathsf{T}(\boldsymbol{x},t) (\boldsymbol{\mathcal V}(\boldsymbol{x},t)- \boldsymbol{\mathcal V}_{2^\ast}(\boldsymbol{x},t)) \rangle = 0,
\end{eqnarray}
we obtain
\begin{equation}
\begin{aligned}
\langle\dot{\mathcal S}(t)\rangle
&=\langle\dot{\mathcal S}_{2^\ast}(t)\rangle
+\frac{\gamma}{T}\langle|\boldsymbol{\mathcal V}(\boldsymbol x,t)-\boldsymbol{\mathcal V}_{2^\ast}(\boldsymbol x,t)|^2\rangle\\
&\geq\langle\dot{\mathcal S}_{2^\ast}(t)\rangle,
\end{aligned}
\label{eq:moment_decomposition_main}
\end{equation}
where the moment-constrained lower bound is
\begin{equation}
\langle\dot{\mathcal S}_{2^\ast}(t)\rangle
=\frac{\gamma}{T}\langle|\boldsymbol{\mathcal V}_{2^\ast}(\boldsymbol x,t)|^2\rangle.
\end{equation}
Using the bound in Eq.~\eqref{eq:work_eq_EPS}, we obtain
\begin{equation}
-\langle W(t)\rangle\leq-\Delta F_\mathrm{neq}(t)
+T\langle\mathcal S_\mathrm{act}(t)\rangle-T\langle\mathcal S_{2^\ast}(t)\rangle.
\label{eq:moment_work_bound_main}
\end{equation}

\subsection{Fluctuation relations}
\label{sec:path_fluctuation}

From its definition, the irreversibility-based entropy production satisfies the integral fluctuation theorem
\begin{equation}\label{eq:summary_ift}
    \langle e^{-\mathcal{R}[\Gamma]} \rangle
    = 1.
\end{equation}
At the steady state, it also obeys a detailed fluctuation theorem,
\begin{equation}\label{eq:summary_dft}
    \frac{P_\mathrm{s} (\mathcal{R})}{P_\mathrm{s} (-\mathcal{R})} = e^{\mathcal R},
\end{equation}
where $P_\mathrm{s} (\mathcal{R}) = \int \mathcal{D} \Gamma \delta ( \mathcal{R} - \mathcal{R}[\Gamma]) P_\mathrm{s} (\bm{x}_0) \mathcal{P} [\Gamma | \bm{x}_0]$ is the steady-state probability density for the irreversibility-based entropy production.

By contrast, the current-based total entropy production 
$\mathcal S$ requires an additional correction to satisfy 
the fluctuation theorem, as shown in Ref.~\cite{huang2026entropy}.
We note that this fluctuation theorem is based on the ratio 
of the path probabilities of a trajectory and its 
time-reversed counterpart within the same forward process.
Thus, the two fluctuation relations differ in general.

If the forward and backward protocols are separately initialized in passive equilibrium, the generalized Crooks relation can be obtained by using the logarithmic ratio of the conditional path probability
\begin{eqnarray}
    \ln \frac{\mathcal{P}_\mathrm{F}[\Gamma|\bm{x}_0]}
    {\mathcal{P}_\mathrm{B}[\Gamma^\dagger|\bm{x}_0^\dagger]}
    =  \mathcal{S}_\mathrm{med} (\tau) + \mathcal{R}_\mathrm{act} (\tau),
\end{eqnarray}
where $\mathcal{P}[\Gamma|\bm{x}_0] = \mathcal{P}[\Gamma]/P_0(\bm{x}_0)$.
It yields
\begin{equation}
    \frac{P_\mathrm{eq}(\bm{x}_0,\bm{\lambda}_0)
    \mathcal{P}_\mathrm{F}[\Gamma|\bm{x}_0]}{
    P_\mathrm{eq}(\bm{x}^\dagger_0,\bm{\lambda}^\dagger_0)
    \mathcal{P}_\mathrm{B}[\Gamma^\dagger|\bm{x}_0^\dagger]
    }
    = e^{\beta (W[\Gamma] -\Delta F)+ \mathcal{R}_\mathrm{act}[\Gamma]},
\end{equation}
where the equilibrium distribution is
\begin{eqnarray}
    P_\mathrm{eq} (\bm{x}, \bm{\lambda})
    = e^{-\beta (E(\bm{x},\bm{\lambda})-F(\bm{\lambda}))},
\end{eqnarray}
$\bm{\lambda}_0 = \bm{\lambda}(0)$, and $\bm{\lambda}^\dagger_0 = \bm{\lambda}(\tau)$.
Using $W[\Gamma^\dagger] = - W[\Gamma]$ and $\mathcal{R}_\mathrm{act} [\Gamma^\dagger] = - \mathcal{R}_\mathrm{act} [\Gamma]$, we obtain the fluctuation relation
\begin{eqnarray}
    \frac{P_\mathrm{F}(W, \mathcal{R}_\mathrm{act})}{P_\mathrm{B}(-W,-\mathcal{R}_\mathrm{act})}
    = e^{\beta(W-\Delta F)+ \mathcal{R}_\mathrm{act}},
\end{eqnarray}
where $P_\mathrm{F} (W,  \mathcal{R}_\mathrm{act})$ and $P_\mathrm{B} (W,  \mathcal{R}_\mathrm{act})$ are the joint probability densities of $W$ and $\mathcal{R}_\mathrm{act}$ in the forward and the backward processes, respectively.
Defining the generalized work $\mathcal{W}(t) \equiv W(t) + T \mathcal{R}_\mathrm{act}(t)$, we can derive the generalized Crooks relation
\begin{eqnarray}\label{eq:summary_crooks}
    \frac{P_\mathrm{F}(\mathcal{W})}{P_\mathrm{B}(-\mathcal{W})}
    = e^{\beta(\mathcal{W} - \Delta F)}.
\end{eqnarray}
This directly yields the generalized Jarzynski equality
\begin{eqnarray}\label{eq:summary_jarzynski}
    \langle e^{-\beta \mathcal{W}} \rangle
    = e^{-\beta \Delta F}.
\end{eqnarray}
Jensen's inequality then gives
\begin{eqnarray}
    -\langle W(t)\rangle \leq - \Delta F(t) + T \langle \mathcal{R}_\mathrm{act} (t) \rangle
\end{eqnarray}
for any finite-duration process initialized in equilibrium.

Related work fluctuation relations have recently been
derived using dual dynamics under the assumption of a
Gibbsian instantaneous stationary distribution
\cite{fan2026active}.
Our formulation explicitly identifies the generalized
work as $W(t)+T\mathcal R_\mathrm{act}(t)$ without
requiring this assumption.
Thus, the equilibrium free-energy difference can be
inferred from the statistics of $W$ and
$\mathcal R_\mathrm{act}$ even when the instantaneous
stationary distribution deviates from the equilibrium
Boltzmann distribution.

\subsection{Entropic bounds}

The squared-velocity form of the mean current-based entropy production gives a bound on integrated currents
\begin{eqnarray}
    \Phi(t) \equiv \int_0^t dt' \bm{\phi}^{\mathsf T}(\bm{x} (t'),t') \diamond \dot{\bm x}(t').
\end{eqnarray}
Applying the Cauchy--Schwarz inequality to the mean nonequilibrium current, we obtain
\begin{align}\label{eq:EPB_rate}
        \langle \dot{\Phi}(t) \rangle^2 &= \langle \bm{\phi}^{\mathsf T} (\bm{x},t) \bm{\mathcal V}(\bm{x},t) \rangle^2 \nonumber \\
&\leq \langle |\bm{\phi} (\bm{x},t)|^2 \rangle \langle |\bm{\mathcal V} (\bm{x},t)|^2 \rangle.
\end{align}
It yields the generalized entropic bound
\begin{eqnarray}\label{eq:summary_entropic_S}
     \langle \dot{\Phi}(t) \rangle^2 \leq \chi_{\phi}(t) \langle \dot{\mathcal{S}} (t) \rangle,
\end{eqnarray}
where
\begin{eqnarray}
    \chi_{\phi}(t) \equiv  \frac{T}{\gamma} \langle |\bm{\phi}(\bm{x},t)|^2 \rangle.
\end{eqnarray}
Thus the current-based entropy production bounds the mean rate of any such current.

For path irreversibility, the generalized entropic bound is not straightforwardly obtained. We first separate the observable into continuous and jump contributions,
\begin{equation}
    \Phi(t) = \Phi_\mathrm{C}(t) + \Phi_\mathrm{J} (t),
\end{equation}
where
\begin{eqnarray}
    \Phi_\mathrm{C}(t) \equiv \int_0^t dt' \bm{\phi}^{\mathsf T}(\bm{x}(t'),t') \circ \dot{\bm x}_\mathrm{C} (t')
\end{eqnarray}
and
\begin{eqnarray}
    \Phi_\mathrm{J}(t) \equiv \int_0^t dt' \bm{\phi}^{\mathsf T}(\bm{x}(t'),t') \diamond \bm{\xi}_\mathrm{act} (t').
\end{eqnarray}
We derive the bound on the rate of each contribution
\begin{equation}
     \langle \dot{\Phi}_\mathrm{C}(t) \rangle^2 \leq \chi_{\phi}(t) \dot{\mathcal R}_\mathrm{C}(t)
\quad \textrm{and} \quad
     \langle \dot{\Phi}_\mathrm{J}(t) \rangle^2 \leq \psi_{\phi}(t) \dot{\mathcal R}_\mathrm{J}(t),
\end{equation}
where
\begin{align}
        \psi_{\phi} (t) &\equiv \frac{1}{4} \int d\bm{x} \int d\bm{z} \ell^2(\bm{x}, \bm{z}, t) a (\bm{x}, \bm{z}, t)
\end{align}
with
\begin{align}
        \ell (\bm{x},\bm{z},t) &\equiv \int_0^1 d\theta \bm{\phi}^{\mathsf T}(\bm{x} + \theta \bm{z},t) \bm{z}, \\
        a(\bm{x},\bm{z},t) &\equiv
    r(\bm{z},t) P(\bm{x},t) + r(-\bm{z},t) P(\bm{x}+\bm{z},t).
\end{align}
The former is derived by applying the inequality in Eq.~\eqref{eq:EPB_rate} by replacing $\boldsymbol{\mathcal{V}}(\boldsymbol{x},t)$ with $\boldsymbol{V}(\boldsymbol{x},t)$ and the latter is derived in Appendix~\ref{app:entropic_jump}.
Combining the bounds on continuous and discrete contributions, we obtain
\begin{align}
        |\langle \dot{\Phi}_\mathrm{C}(t) \rangle + \langle \dot{\Phi}_\mathrm{J}(t) \rangle|
        &\leq |\langle \dot{\Phi}_\mathrm{C}(t) \rangle| + |\langle \dot{\Phi}_\mathrm{J}(t) \rangle| \nonumber \\
    &\leq \sqrt{\chi_{\phi}(t) \dot{\mathcal R}_\mathrm{C}(t)} + \sqrt{\psi_{\phi}(t) \dot{\mathcal R}_\mathrm{J}(t)}.
\end{align}
Applying the Cauchy--Schwarz inequality, we obtain the generalized entropic bound for the irreversibility-based entropy production
\begin{eqnarray}\label{eq:summary_entropic_R}
    \langle \dot{\Phi}(t) \rangle^2
    \leq  (\chi_{\phi}(t) + \psi_{\phi}(t)) \langle \dot{\mathcal R} (t) \rangle.
\end{eqnarray}
The jump contribution introduces the nonnegative kinetic factor $\psi_{\phi}(t)$. If the two mean entropy-production rates are equal, the current-based bound is at least as tight because $\chi_{\phi}(t)\leq\chi_{\phi}(t)+\psi_{\phi}(t)$. In general, both the entropy-production rates and the kinetic factors matter, so neither current bound is uniformly stronger.

\subsection{Efficiency and power bounds}

Finally, we consider an active heat engine, alternately coupled to two reservoirs characterized by ($T_\mathrm{h}, r_\mathrm{h}(\bm z)$) and ($T_\mathrm{c}, r_\mathrm{c}(\bm z)$), with $T_\mathrm h>T_\mathrm c>0$.
We denote the heat supplied by the hot reservoir and heat dissipated into the cold reservoir during a single cycle of duration $\tau$ by $\mathcal{Q}_\mathrm{h}(\tau)$ and $\mathcal{Q}_\mathrm{c}(\tau)$, respectively.
At the periodic steady state, the first law yields
\begin{eqnarray}
    \langle W_\mathrm{out}(\tau)\rangle = \langle\mathcal{Q}_\mathrm{h}(\tau)\rangle-\langle\mathcal{Q}_\mathrm{c}(\tau)\rangle,
\end{eqnarray}
where $W_\mathrm{out}(\tau)$ is the work extracted over a single cycle.

We define the apparent efficiency as
\begin{eqnarray}
    \eta_\mathrm{act} = \frac{\langle W_\mathrm{out}(\tau) \rangle}{\langle \mathcal{Q}_\mathrm{h}(\tau) \rangle}.
\end{eqnarray}
We note that this efficiency does not account for the energy consumption of active particles~\cite{pietzonka2019autonomous,holubec2020active,fodor2021active,wiese2024modeling}.
By substituting the first law into the second laws, we obtain
\begin{align}
    \langle \mathcal{S}(\tau) \rangle = \frac{\langle \mathcal{Q}_\mathrm{h}(\tau)\rangle}{T_\mathrm{c}} \left( \eta_\mathcal{S} - \eta_\mathrm{act} \right)\geq0, \label{eq:entropy_efficiency_S} \\
    \langle \mathcal{R}(\tau) \rangle = \frac{\langle \mathcal{Q}_\mathrm{h}(\tau)\rangle}{T_\mathrm{c}} \left( \eta_\mathcal{R} - \eta_\mathrm{act} \right)\geq0 \label{eq:entropy_efficiency_R},
\end{align}
where
\begin{align}\label{eq:summary_efficiency_defs}
\eta_{\mathcal S}&\equiv\eta_\mathrm C+\frac{T_\mathrm c\langle\mathcal S_\mathrm{act}(\tau)\rangle}{\langle\mathcal Q_\mathrm h(\tau)\rangle},\nonumber\\
\eta_{\mathcal R}&\equiv\eta_\mathrm C+\frac{T_\mathrm c\langle\mathcal R_\mathrm{act}(\tau)\rangle}{\langle\mathcal Q_\mathrm h(\tau)\rangle},
\end{align}
and
\begin{equation}
    \eta_\mathrm{C} = 1 - \frac{T_\mathrm{c}}{T_\mathrm{h}}
\end{equation}
is the Carnot efficiency.
The two second laws therefore imply
\begin{eqnarray}\label{eq:summary_efficiency}
    \eta_\mathrm{act} \leq \min [ \eta_\mathcal{S}, \eta_\mathcal{R} ].
\end{eqnarray}

As in the second-law work bounds, an apparent efficiency beyond the Carnot efficiency therefore requires both active corrections to be positive.
If the hot reservoir is passive, i.e. $r_\mathrm{h} (\boldsymbol{z}) = 0$, the apparent efficiency reduces to the conventional thermal efficiency.
The positivity of both corrections is then a necessary condition for the cold active reservoir to enable the thermal efficiency to exceed the Carnot efficiency.

By applying the entropic bound to the heat from the hot reservoir, we obtain
\begin{eqnarray}\label{eq:summary_heat}
    \langle \mathcal{Q}_\mathrm{h}(\tau) \rangle^2 \leq
    \tau \min [\bar{\chi}_\mathrm{h} \langle \mathcal{S}(\tau) \rangle, (\bar{\chi}_\mathrm{h} + \bar{\psi}_\mathrm{h}) \langle \mathcal{R}(\tau) \rangle],
\end{eqnarray}
where $\bar{\chi}_\mathrm{h} = (1/\tau) \int_0^\tau dt' \chi_{\phi}(t') I_\mathrm{h}(t')$ and $\bar{\psi}_\mathrm{h} = (1/\tau) \int_0^\tau dt' \psi_{\phi}(t') I_\mathrm{h}(t')$ with respect to $\bm{\phi}(\bm{x},t) = \bm{f}(\bm{x},t)$.
Here the indicator $I_\mathrm{h}(t)$ takes unity when the system is coupled to the hot reservoir, and takes zero otherwise.
By substituting Eqs.~\eqref{eq:entropy_efficiency_S} and \eqref{eq:entropy_efficiency_R} into Eq.~\eqref{eq:summary_heat} separately, we obtain the two independent power-efficiency bounds
\begin{align}\label{eq:summary_power}
\mathsf P&\leq\frac{\bar\chi_\mathrm h}{T_\mathrm c}\eta_\mathrm{act}(\eta_{\mathcal S}-\eta_\mathrm{act}),\nonumber\\
\mathsf P&\leq\frac{\bar\chi_\mathrm h+\bar\psi_\mathrm h}{T_\mathrm c}\eta_\mathrm{act}(\eta_{\mathcal R}-\eta_\mathrm{act}),
\end{align}
where $\mathsf P\equiv \langle W_\mathrm{out} (\tau) \rangle / \tau$ is the power output.
The results demonstrate that the active engines are subject to two independent  limitations on their performance, unlike passive engines.
Thus the understanding of both types of entropy production and their corresponding second laws is crucial to find the principle for enhancing the performance of active engines beyond the traditional limitations.

\begin{figure*}[t]
\centering
\includegraphics[width=\linewidth]{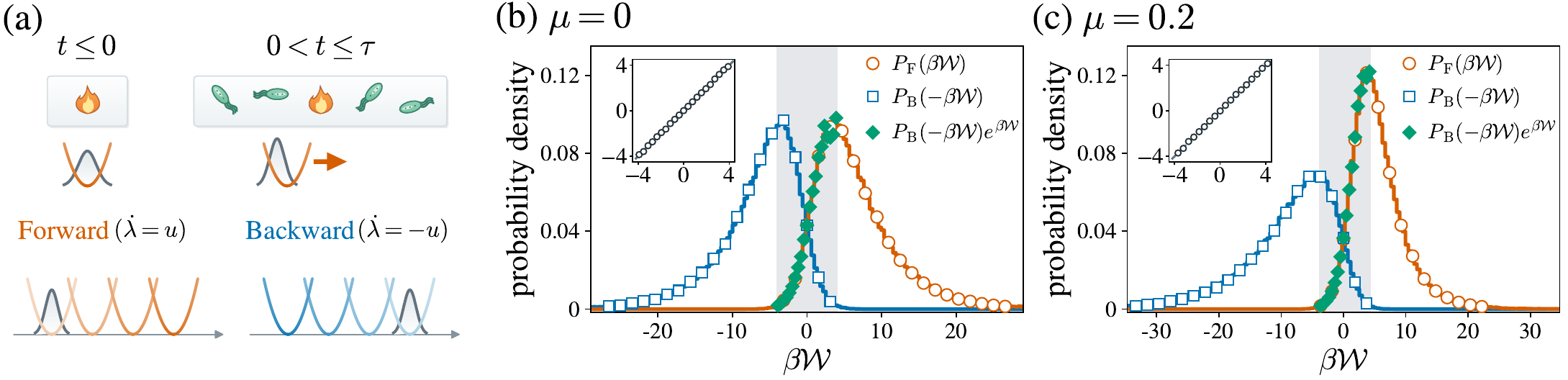}
\caption{
Generalized Crooks relation for a particle in a translating harmonic potential.
(a) Schematic illustration of the forward and backward processes.
In both processes, the particle is initially in passive equilibrium, and the active noise is switched on during driving.
The trap moves at constant velocities $u$ and $-u$ in the forward and backward processes, respectively.
(b,c) Distributions of the generalized work for $\mu=0$ and $0.2$, respectively.
Orange and blue curves show histograms of $\beta\mathcal W$ for the forward process and $-\beta\mathcal W$ for the backward process, respectively.
Green diamonds show the exponentially weighted backward density.
The insets show the logarithmic ratio of the forward and reflected backward densities, with dashed lines indicating the theoretical prediction.
Gray bands indicate the ranges used for the green diamonds and the insets.
}
\label{fig:translating_trap}
\end{figure*}

\section{Examples}

In this section, we consider several examples to verify the generalized fluctuation relations and the bounds on extracted work. We also examine whether the work bounds can be attained at finite work extraction. For simplicity, we focus on one-dimensional single-particle systems with a conservative force, $f(x,\lambda)=-\partial_x U(x,\lambda)$. In the following examples and the corresponding Appendices, we omit boldface for one-dimensional variables. The active noise is modeled as Poisson shot noise,
\begin{equation}
    \xi_{\rm act}(t)=\sum_j A_j\delta(t-t_j),
\end{equation}
where the jump times $t_j$ occur with a prescribed rate $\Lambda(t)$ and the amplitudes $A_j$ are sampled independently of the particle position and of previous jumps, yielding a time-independent jump-amplitude density.
Throughout the examples, we use the Gaussian distribution $\mathcal N(\mu,\sigma^2)$ for the jump-amplitude density and set $T=\gamma=1$, except for the second example where experimentally measured results are used.

\subsection{Generalized fluctuation relations}
\label{sec:abp}

\subsubsection{Particle in a translating harmonic trap}

We first test the generalized Crooks relation for a particle confined in a translating harmonic potential
\begin{equation}
U(x,\lambda(t))=\frac{k}{2}(x-\lambda(t))^2,
\label{eq:example_translating_potential}
\end{equation}
where $k$ is the stiffness and $\lambda(t)$ is the externally controlled trap center. The active jump rate is fixed at $\Lambda_0$ during the driving process.

For the forward process, the particle is initially prepared in the passive equilibrium distribution $P_{\rm eq}(x,\lambda_0)$ with the active noise switched off. At $t=0$, the active noise is switched on and the trap center moves from $\lambda_0$ to $\lambda_\tau>\lambda_0$ with constant velocity $\dot\lambda(t)=u$ and time-independent jump rate $\Lambda_0$. The backward protocol starts from $P_{\rm eq}(x,\lambda_\tau)$ and moves the trap back to $\lambda_0$ with $\dot\lambda(t)=-u$. Figure~\ref{fig:translating_trap}(a) schematically illustrates both processes.

We numerically evaluate the distributions of $\mathcal W(\tau)=W(\tau)+T\mathcal R_{\rm act}(\tau)$ for the forward and backward processes. 
We use $k=u=\Lambda_0=\sigma=1$ and $\tau=5$.
The equilibrium free energy is independent of the trap center, and thus $\Delta F=0$. Figures~\ref{fig:translating_trap} (b) and (c) show the forward and reflected backward distributions for symmetric ($\mu=0$) and asymmetric ($\mu=0.2$) jumps, respectively. The exponentially weighted backward density $P_{\rm B}(-\mathcal W)e^{\beta\mathcal W}$ and the logarithmic ratio of forward and reflected backward densities in the insets show great agreement with the generalized Crooks relation. The simulation parameters and numerical procedure are given in Appendix~\ref{app:numericalexample}.

\begin{figure*}[!t]
\centering
\includegraphics[width=\linewidth]{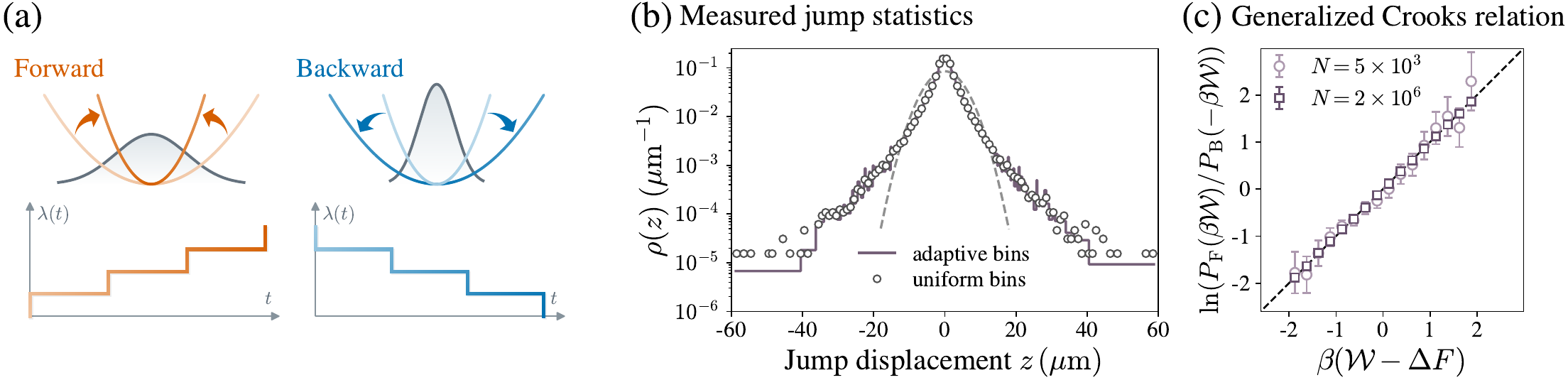}
\caption{
Protocols, jump-amplitude density, and generalized Crooks relation in a model using empirical jump statistics.
(a) Schematic illustration of the forward and backward processes.
(b) Histograms of the jump-amplitude density $\rho(z)$ obtained using uniform bins (open circles) and adaptive bins (step curve).
The dashed line shows a Gaussian distribution with the measured mean and variance.
(c) Logarithmic ratio of the forward and reflected backward generalized-work densities for $\lambda_1/\lambda_0=4$, using $N=5\times10^3$ (light violet circles) and $N=2\times10^6$ (dark violet squares) trajectories per process.
The dashed line indicates the theoretical prediction.
Error bars represent approximate 95\% counting intervals.
}
\label{fig:measured_jump_crooks}
\end{figure*}

\subsubsection{Free-energy estimation with empirical jump statistics}
\label{sec:measured_jump_inference}

We next test free-energy inference in a model using measured colloidal jump statistics~\cite{williams2022confinement}.
The trap center is fixed and its stiffness varies:
\begin{eqnarray}
    U(x,\lambda(t)) = \frac{1}{2} \lambda(t) x^2.
\end{eqnarray}
The forward and backward processes start from passive equilibrium at $\lambda_0$ and $\lambda_1$, respectively, giving
\begin{eqnarray}
    \Delta F = \frac{1}{2} T \ln \frac{\lambda_1}{\lambda_0}.
\end{eqnarray}
In the forward process, the stiffness increases from $\lambda_0$ to $\lambda_1$ through $M$ piecewise-constant steps of equal duration,
including instantaneous changes at both endpoints.
In the backward process, the stiffness decreases from $\lambda_1$ to $\lambda_0$ according to the time-reversed schedule.
Figure~\ref{fig:measured_jump_crooks}(a) illustrates the protocols with $M=3$.
The forward protocol is explicitly given in
Eq.~\eqref{eq:measured_noise_protocol}.

The normalized jump-amplitude density $\rho(z)$ and jump rate $\Lambda_0$, with $r(z,t)=\Lambda_0\rho(z)$ during driving, are estimated from the measured jump statistics. Figure~\ref{fig:measured_jump_crooks}(b) shows the measured jump-amplitude density together with its adaptive-bin representation. The estimation of the jump statistics and the numerical procedure are described in Appendix~\ref{app:measured_jump_free_energy}.

We use $\lambda_0=0.01$, $\tau=20$, $T=1$, and $M=64$.
We set $T/\gamma=0.0439~\mu\mathrm{m}^2\mathrm{s}^{-1}$
as in Ref.~\cite{williams2022confinement} and
$\Lambda_0=0.29643~\mathrm{s}^{-1}$ based on the measured
waiting-time statistics.
Figure~\ref{fig:measured_jump_crooks}(c) shows the
results for $\lambda_1/\lambda_0=4$, demonstrating that
the logarithmic ratio of the generalized-work densities
approaches the theoretical prediction as the sample
size increases.

In addition, we estimate $\Delta F$ using the generalized Jarzynski relation and the estimation method based on the generalized Crooks relation~\cite{shirts2003equilibrium}.
The former uses only trajectories from the forward process, whereas the latter uses trajectories from both the forward and backward processes.
For comparison, we also estimate $\Delta F$ using the conventional Crooks relation with the original work $W$ instead of the generalized work $\mathcal{W}$.
The details of the estimators are described in Appendix~\ref{app:measured_jump_free_energy}.
Figure~\ref{fig:measured_jump_free_energy}(a) shows that the root-mean-square errors (RMSEs) of both methods based on the generalized fluctuation relations decrease with increasing sample size, whereas the error obtained using the original work remains nearly unchanged.
Figure~\ref{fig:measured_jump_free_energy}(b) compares
the estimated free-energy differences for
$\lambda_1/\lambda_0=2$, $4$, and $8$.

\begin{figure}[!t]
\RaggedRight
\includegraphics[width=0.82\linewidth]{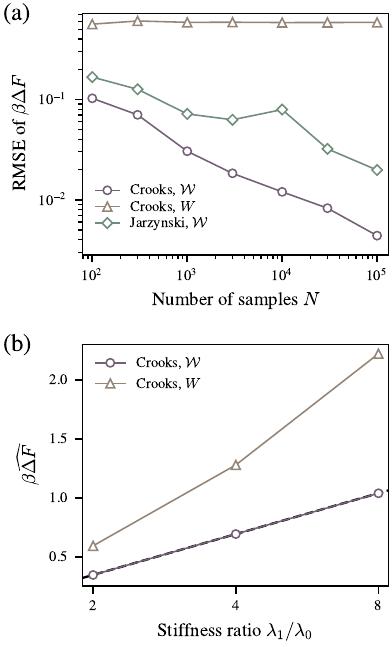}
\caption{
Free-energy estimation in a model using empirical jump statistics.
(a) Root-mean-square error (RMSE) of the free-energy estimates as a function of sample size. (b) Estimates of the free-energy difference for different protocols with $\lambda_1/\lambda_0=2$, $4$, and $8$. Circles, triangles, and diamonds represent estimates based on the generalized Crooks relation with $\mathcal W$, the conventional Crooks relation with $W$, and the generalized Jarzynski relation with $\mathcal W$, respectively.
The dashed line in (b) shows the theoretical prediction.
}
\label{fig:measured_jump_free_energy}
\end{figure}

The estimation based on the generalized Crooks relation accurately reproduces the theoretical values indicated by the dashed line, whereas that based on the conventional Crooks relation exhibits a systematic deviation.
These results demonstrate that the generalized fluctuation relations enable us to estimate equilibrium free-energy differences even in the presence of active noise, provided that the forward and backward processes are initialized in passive equilibrium.

\begin{figure*}[t]
\centering
\includegraphics[width=\linewidth]{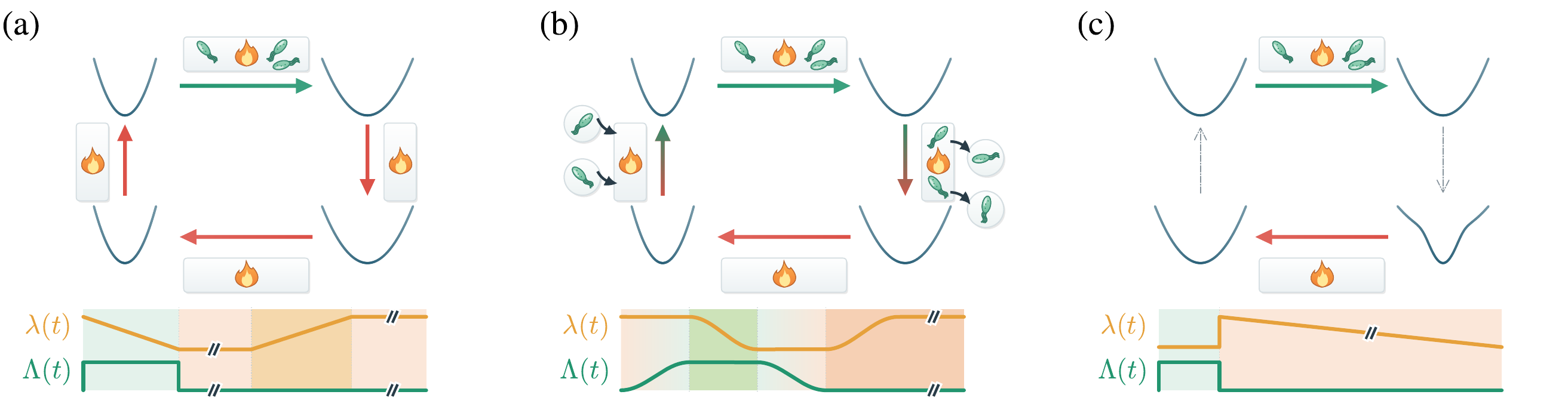}
\caption{
Schematics of (a) active Stirling cycle with abrupt switching, (b) active Stirling cycle with smooth switching, and (c) active charging--extraction cycle.
The upper schematics present the engine cycles and the lower diagrams show the time evolutions of protocol (orange) and active jump rate (green).
For (c), the orange curve schematically represents the potential change.
}
\label{fig:active_cycles}
\end{figure*}

\subsection{Work bounds and their attainability}
\label{sec:active_energy_converter}

To verify the work extraction bounds, we now consider cyclic processes operating as active engines, as schematically illustrated in Fig.~\ref{fig:active_cycles}. We compare the extracted work with the current-based, irreversibility-based, excess, and moment-refined bounds, and then examine the attainability of the first two bounds. In all three examples, the particle remains coupled to a thermal reservoir at a fixed temperature $T$, while the potential and the active jump rate are controlled externally.
We use two stiffness values, $\lambda_1=1.1$ and
$\lambda_2=1$, and measure time in units of the relaxation
time $\tau_\mathrm{R}=\gamma/\lambda_2$.

Each cycle starts from and returns to its initial passive equilibrium state, and thus $\Delta F(\tau) = 0$.
Applying the second-law bound, the bound on the work per cycle is then
\begin{equation}
-\langle W(\tau)\rangle\leq T\min[\langle\mathcal S_{\rm act}(\tau)\rangle,
\langle\mathcal R_{\rm act}(\tau)\rangle].
\label{eq:example_cycle_work_bounds}
\end{equation}
The excess and moment-refined bounds further give
\begin{equation}
\begin{aligned}
-\langle W(\tau)\rangle&\leq T\mathcal I(\tau),\\
-\langle W(\tau)\rangle&\leq T\langle\mathcal S_{\rm act}(\tau)\rangle-T\langle\mathcal S_{2^\ast}(\tau)\rangle.
\end{aligned}
\label{eq:harmonic_four_work_bounds}
\end{equation}
Since $\langle\mathcal S_{\rm hk}(\tau)\rangle=0$ for these confined one-dimensional systems, the orthogonal current-excess bound in Eq.~\eqref{eq:orthogonal_excess_work_main} coincides with the current-based total-entropy bound.

\subsubsection{Active Stirling cycle with abrupt switching}
\label{sec:work_crossover}

\begin{figure}[!t]
\RaggedRight
\includegraphics[width=0.85\linewidth]{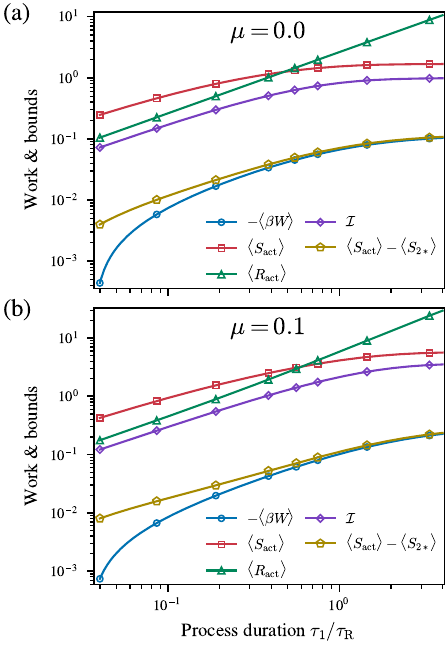}
\caption{
Extracted work and work bounds as functions of the process duration $\tau_1$ in the active Stirling cycle with abrupt switching illustrated in Fig.~\ref{fig:active_cycles}(a), for (a) $\mu=0$ and (b) $\mu=0.1$.
Curves with blue circles, red squares, green triangles, purple diamonds, and yellow pentagons represent the dimensionless extracted work $-\beta\langle W(\tau)\rangle$ and its four bounds $\langle\mathcal S_{\rm act}(\tau)\rangle$, $\langle\mathcal R_{\rm act}(\tau)\rangle$, $\mathcal I(\tau)$, and $\langle\mathcal S_{\rm act}(\tau)\rangle-\langle\mathcal S_{2^\ast}(\tau)\rangle$, respectively.
Symbols are merely added to distinguish the curves.
}
\label{fig:duration_crossover}
\end{figure}

In the first example, we consider the harmonic potential
\begin{equation}
    U(x,\lambda(t))=\frac{1}{2}\lambda(t) x^2 ,
\end{equation}
with time-dependent stiffness $\lambda(t)$.
The active jump rate is $\Lambda_0$ when the active bath is connected and zero when it is disconnected.
The cycle consists of two isochoric and two isothermal strokes, as illustrated in Fig.~\ref{fig:active_cycles}(a). The four stages are as follows.
\begin{enumerate}[label=(\roman*)]
    \item \emph{Active expansion.} Starting from passive equilibrium at $\lambda_1$, the active bath is connected and the stiffness decreases linearly from $\lambda_1$ to $\lambda_2<\lambda_1$ over a time $\tau_1$.
    \item \emph{Relaxation after expansion.} The active bath is immediately disconnected, and the particle relaxes at fixed $\lambda_2$. The process duration is much longer than the relaxation time $\tau_\mathrm{R}$, so the final distribution is the passive equilibrium distribution at $\lambda_2$.
    \item \emph{Passive compression.} With the active bath disconnected, the stiffness increases linearly from $\lambda_2$ to $\lambda_1$ over the same duration $\tau_1$.
    \item \emph{Relaxation after compression.} The stiffness is fixed at $\lambda_1$ and the system returns to its initial passive equilibrium state.
\end{enumerate}
The linear drift permits an analytic solution for the Fourier transform of the probability density and current, together with closed time evolution equations for position moments. We evaluate all four bounds by numerically evaluating the inverse Fourier transform and relevant integral expressions, as described in Appendix~\ref{app:active_energy_converter}.

Figures~\ref{fig:duration_crossover} (a) and (b) show the extracted work and the four bounds as functions of $\tau_1$ for $\mu=0$ and $0.1$, respectively. The other parameters are fixed as  $\Lambda_0=20$ and $\sigma=0.5$. As $\tau_1$ increases, $\langle\mathcal R_{\rm act}(\tau)\rangle$ grows linearly in the slow-driving regime, whereas $\langle\mathcal S_{\rm act}(\tau)\rangle$ approaches a finite value. This difference arises because in the stationary state, the mean rate $\langle\dot{\mathcal R}_{\rm act}(t)\rangle$ remains nonzero while $\langle\dot{\mathcal S}_{\rm act}(t)\rangle$ vanishes. Consequently, the irreversibility-based bound is tighter for small $\tau_1$ and the current-based bound is tighter for large $\tau_1$.

The excess bound previously obtained in
Ref.~\cite{datta2022second} is tighter than both total-entropy bounds as expected.
However, the bound with moment constraints is the tightest in the considered regime.
This example highlights the usefulness of the current-based formulation, which provides an alternative way to refine thermodynamic bounds by exploiting its direct relation to the probability current.
Our framework thus not only extends existing thermodynamic relations to active dynamics but also enables us to obtain tighter bounds than those previously established.

\subsubsection{Active Stirling cycle with smooth switching}
\label{sec:current_attainability}

In the first example, the active bath is instantaneously connected or disconnected, and thus the system is away from its stationary state at the beginning of the active expansion. The resulting relaxation keeps both work bounds above the extracted work even when the stiffness changes slowly. To demonstrate the attainability of the current-based bound, we consider a different Stirling cycle of the same system, where the jump rate $\Lambda(t)$ changes gradually during the isochoric processes, as illustrated in Fig.~\ref{fig:active_cycles}(b). To describe the smooth variation of the control parameters, we use an auxiliary function
\begin{equation}
h(u)=\frac{1-\cos(\pi u)}{2},
\end{equation}
which increases monotonically from $0$ to $1$ in the range $0\leq u \leq 1$.
We use the same parameters as in the first example unless otherwise stated. Each controlled stage lasts $\tau_1$, and the final passive relaxation is sufficiently long. The cycle consists of the following stages.

\begin{figure}[t]
\RaggedRight
\includegraphics[width=.85\linewidth]{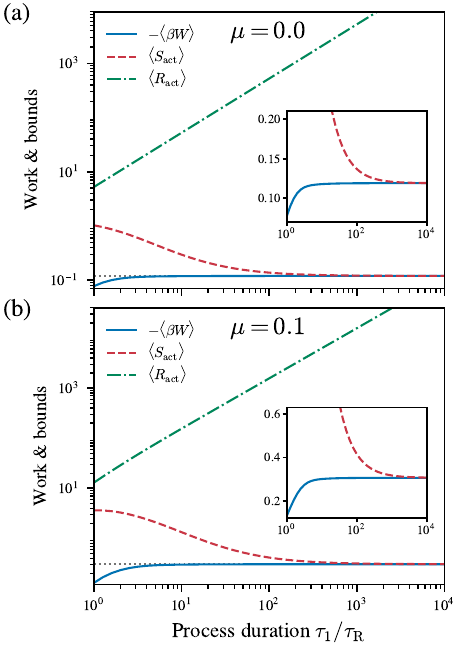}
\caption{
Attainability of the current-based work bound in the active Stirling cycle with smooth switching illustrated in Fig.~\ref{fig:active_cycles}(b).
The extracted work and its bounds are shown as functions of the process duration $\tau_1$ for (a) $\mu=0$ and (b) $\mu=0.1$.
Blue solid, red dashed, and green dash-dotted lines represent $-\beta\langle W(\tau)\rangle$, $\langle\mathcal S_{\rm act}(\tau)\rangle$, and $\langle\mathcal R_{\rm act}(\tau)\rangle$, respectively.
Dotted horizontal lines indicate the quasistatic limit of the extracted work.
The insets show enlarged views of the approach to the quasistatic limit.
}
\label{fig:current_attainability}
\end{figure}

\begin{enumerate}[label=(\roman*)]
    \item \emph{Isochoric activation.} Initially, the system is prepared in the passive equilibrium state at $\lambda_1$. The stiffness is fixed at $\lambda_1$, and the jump rate increases from zero to $\Lambda_0$ according to
    \begin{equation}
        \Lambda(t) =\Lambda_0 h\left( \frac{t}{\tau_1} \right),\,\, 0<t<\tau_1.
    \end{equation}
    
    \item \emph{Active expansion.} The jump rate is fixed at $\Lambda_0$, and the stiffness changes from $\lambda_1$ to $\lambda_2$ according to
    \begin{equation}
    \lambda(t)=\lambda_1-(\lambda_1-\lambda_2)h\left(\frac{t-\tau_1}{\tau_1}\right), \,\, \tau_1<t<2\tau_1.
    \end{equation}

    \item \emph{Isochoric deactivation.} The stiffness is fixed at $\lambda_2$, and the jump rate decreases to zero according to
    \begin{equation}
    \Lambda(t)=\Lambda_0 - \Lambda_0 h \left(\frac{t - 2\tau_1}{\tau_1} \right),\,\,2\tau_1 < t < 3\tau_1.
    \end{equation}

    \item \emph{Passive compression and relaxation.} The jump rate remains zero, and the stiffness changes from $\lambda_2$ to $\lambda_1$ according to
    \begin{equation}
    \lambda(t)=\lambda_2+(\lambda_1-\lambda_2)h\left( \frac{t-3\tau_1}{\tau_1} \right),\,\, 3\tau_1<t<4\tau_1.
    \end{equation}
    After that, the stiffness is fixed at $\lambda_1$ and the system relaxes to its initial passive equilibrium state.
\end{enumerate}

Figures~\ref{fig:current_attainability}(a) and (b) show the extracted work and both work bounds as functions of $\tau_1$  for $\mu=0$ and $0.1$, respectively. As the duration increases, the extracted work and the current-based bound approach the same nonzero value, demonstrating the attainability of the current-based bound. In contrast, $\langle\mathcal R_{\rm act}(\tau)\rangle$ again grows linearly with $\tau_1$, so the irreversibility-based bound becomes looser. The quasistatic extracted work is given by Eq.~\eqref{eq:attainability_slow_work} in Appendix~\ref{app:active_energy_converter}, and the asymptotic behavior of both entropy productions is derived in Appendix~\ref{app:slow_cycle}.

\subsubsection{Active charging--extraction cycle}
\label{sec:irreversibility_attainability}

The final example is designed to attain the irreversibility-based work bound. The cycle consists of active charging and work extraction, as illustrated in Fig.~\ref{fig:active_cycles}(c).
During active charging, the potential is fixed at
\begin{equation}
U_0(x)=\frac{1}{2}\lambda_2 x^2,
\end{equation}
and initially the system is in equilibrium. The active bath is then connected for a time interval $\delta$. Here we choose a constant jump rate during charging and the variance of the jump distribution as
\begin{equation}
\Lambda=\frac{\delta}{\tau_\mathrm{R}^2},\qquad \sigma^2=\frac{2T}{\lambda_2} \left( \frac{\tau_\mathrm{R}}{\delta} \right)^2,
\label{eq:example_charging_scaling}
\end{equation}
and consider only symmetric jumps with $\mu=0$, keeping the mean active correction constant,
\begin{equation}
\begin{aligned}
\langle\mathcal R_{\rm act}(\delta)\rangle
&=\frac{1}{T}\left\langle\sum_{t_j\leq\delta}
\big[U_0(x(t_j))-U_0(x(t_j^-))\big]\right\rangle\\
&=\frac{\lambda_2}{2T}\nu_\mathrm{J}\sigma^2=1,
\end{aligned}
\label{eq:example_fixed_charging_input}
\end{equation}
where $\nu_\mathrm{J} = \Lambda \delta$ is the mean jump count during the charging  process.
In the work extraction process, the active bath is disconnected and the potential is instantaneously changed to
\begin{equation}
U_*(x)=-T\ln P(x,\delta)+F_*,
\label{eq:example_matching_potential}
\end{equation}
where $P(x,\delta)$ is the distribution at the end of charging, and $F_*$ is the equilibrium free energy of $U_*$. 
After this instantaneous change, $P(x,\delta)$ becomes an equilibrium
distribution of the changed potential.
The potential then returns quasistatically to $U_0(x)$.

The work extracted during the initial quench is
\begin{equation}
\begin{aligned}
-\langle W_{\rm quench}\rangle
&=\int dx\,[U_0(x)-U_*(x)]P(x,\delta)\\
&=T D(P(x,\delta)\Vert P(x,0))+F_0-F_*,
\end{aligned}
\label{eq:example_quench_work}
\end{equation}
where $P(x,0)=\exp[-\beta(U_0(x)-F_0)]$ is the initial equilibrium distribution and $F_0$ is the corresponding equilibrium free energy. The work extracted during the quasistatic return is $-\langle W_{\rm return}\rangle=F_*-F_0$. Adding both contributions, we obtain the total extracted work
\begin{equation}
-\langle W(\tau)\rangle=T D(P(x,\delta)\Vert P(x,0)),
\label{eq:example_recovered_free_energy}
\end{equation}
independently of the particular quasistatic return protocol.

\begin{figure}[t]
\RaggedRight
\includegraphics[width=.85\linewidth]{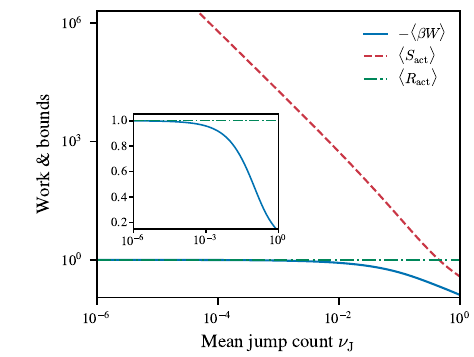}
\caption{
Attainability of the irreversibility-based work bound in the active charging--extraction cycle illustrated in Fig.~\ref{fig:active_cycles}(c).
The extracted work and its bounds are shown as functions of the mean jump count $\nu_\mathrm{J}$.
Blue solid, red dashed, and green dash-dotted lines represent $-\beta\langle W(\tau)\rangle$, $\langle\mathcal S_{\rm act}(\tau)\rangle$, and $\langle\mathcal R_{\rm act}(\tau)\rangle$, respectively.
The inset shows an enlarged view of the approach to the irreversibility-based work bound as $\nu_\mathrm{J}\to0$.
}
\label{fig:energy_conversion}
\end{figure}

Figure~\ref{fig:energy_conversion} shows the extracted work and both second-law work bounds as functions of the mean jump count $\nu_\mathrm{J}$. As the charging duration decreases, the work approaches $T\langle\mathcal R_{\rm act}(\tau)\rangle$, demonstrating the attainability of the irreversibility-based bound. In this example, $\langle\mathcal S_{\rm act}(\tau)\rangle$ becomes very large and provides a loose bound. Details are given in Appendix~\ref{app:rare_pulse}.

\section{Conclusion and outlook}
\label{sec:conclusion}

In this work, we developed a thermodynamic framework for overdamped systems driven by thermal fluctuations and active L\'evy jumps. A vanishing total probability current does not imply reversible dynamics in active L\'evy systems because drift--diffusion and active-jump contributions to the probability current can cancel even when detailed balance remains broken.
To understand the thermodynamic implications of this distinction, we compared two definitions of entropy production that coincide in conventional passive overdamped Langevin dynamics. One is the current-based entropy production introduced in Ref.~\cite{huang2026entropy}, and the other is defined from trajectory irreversibility.
Each entropy production quantifies a different aspect of nonequilibrium dynamics. We analyzed their physical meanings and derived the thermodynamic relations associated with each. We also generalized the Hatano--Sasa framework and constructed corresponding excess--housekeeping decompositions. Although the mean total entropy productions have no universal ordering, the mean current-based excess entropy production is no smaller than its irreversibility-based counterpart.

The two entropy productions yield generalized second-law inequalities in which active corrections bound the additional extractable work. For conservative forces and symmetric jump statistics, the irreversibility-based active correction equals the energy supplied by active jumps divided by the thermal bath temperature. The energy input therefore bounds the additional work extractable beyond the decrease in free energy. In the general case, the mean active corrections depend on the averaged inner products of the active-jump contribution to the local mean velocity with the total local mean velocity and the negative applied force, for the current-based and irreversibility-based entropy productions, respectively. Consequently, the magnitude of the energy input or the active-jump contribution to the probability current does not solely determine the work bound, but the alignment of the active-jump contribution to the local mean velocity with the total local mean velocity or external force also matters. The irreversibility-based correction additionally contains a contribution from the asymmetry of the jump statistics. Thus, unequal rates for jumps of equal magnitude in opposite directions may increase the upper bound on extractable work.

The absence of a universal ordering between the mean entropy productions allows either work bound to be tighter, depending on the driving regime. We demonstrated that, in an active engine model, increasing the process duration can reverse the ordering of the two bounds. We further demonstrated that each bound can be approached under distinct conditions. In each limit, one entropy production vanishes while the other diverges, and the mean extracted work remains finite and positive. These limits show that saturation of the current-based work bound can coexist with diverging irreversibility-based entropy production and therefore does not imply reversible operation.

In addition, the excess--housekeeping decompositions provide bounds on the protocol work. In particular, the irreversibility-based decomposition
recovers the work bound previously established for
cyclic active engines in Ref.~\cite{datta2022second}. Our framework also provides a straightforward way to extend an existing lower bound on entropy production under position-moment constraints to active L\'evy dynamics and use it to refine the work bound. We demonstrate that the resulting bound can be tighter even than the irreversibility-based excess bound. These results illustrate how the present framework can effectively extend existing thermodynamic relations to active dynamics and yield tighter bounds on work extraction in active systems.

We additionally derived generalized Crooks and Jarzynski relations from the irreversibility-based entropy production. Mechanical work alone does not generally satisfy the conventional work fluctuation relations, whereas these relations hold for the generalized work \(W(\tau)+T\mathcal R_{\rm act}(\tau)\). The generalized fluctuation relations hold when both the forward and backward processes are separately initialized in the passive equilibrium distributions.
Using empirical jump statistics, we demonstrated the
applicability of these relations to equilibrium free-energy
inference without imposing the Gibbsian instantaneous
stationary state condition considered in
Ref.~\cite{fan2026active}.

We finally derived generalized entropic bounds, apparent efficiency bounds, and power--efficiency trade-off relations associated with both entropy productions. The entropic bounds show that irreversibility-based entropy production also constrains the magnitude of mean accumulated currents even though it does not directly quantify the total probability current. The two formulations provide complementary constraints with different prefactors, so their relative tightness cannot be inferred solely from the magnitudes of the entropy productions.

Consequently, our results provide a basis for extending existing thermodynamic relations to active dynamics and exploring thermodynamic limitations in active systems. They also show how equilibrium thermodynamic information can be recovered from trajectories of active systems. Promising directions for future work include generalizations of thermodynamic relations, such as thermodynamic uncertainty relations, thermodynamic speed limits, and nonequilibrium fluctuation-response theory, with particular attention to which entropy production is associated with each relation.
Exploring the relation between detailed balance and
probability currents in other models of active systems,
including active Ornstein--Uhlenbeck particles and
active Brownian particles, would also be interesting.
Finally, controlled force pulses in optical traps may offer an experimental way to test the predicted work and fluctuation relations.

\par\medskip
\section*{Data and code availability}
The numerical data and code supporting the findings of this study are available from the authors upon reasonable request.

\section*{Acknowledgments}

This research was supported by an appointment to the JRG Program at the APCTP through the
Science and Technology Promotion Fund and Lottery Fund of the Korean Government. This was
also supported by the Korean Local Governments - Gyeongsangbuk-do Province and Pohang City.
This work was supported by the National Research Foundation of Korea (NRF) grant funded by
the Korean government (MSIT) (RS-2025-00557038).

\appendix
\renewcommand{\theequation}{\Alph{section}\arabic{equation}}

\section{Identity for mean current observables}\label{app:ST}

\setcounter{equation}{0}

For convenience, we occasionally omit function arguments in the Appendices when no ambiguity arises, and write $\bm z_s=\bm x(s)-\bm x(s^-)$ for a jump at time $s$. Using It\^o's lemma extended to Marcus calculus, we obtain
\begin{align}
&\left\langle\int_0^\tau\bm{\phi}^{\mathsf T}(\bm x,t)\diamond d\bm x\right\rangle\nonumber\\
&=\int_0^\tau dt\int d\bm x\,P\left[\bm{\phi}^{\mathsf T}\frac{\bm f}{\gamma}+{\frac{T}{\gamma}}\bm{\nabla}^{\mathsf T} \bm{\phi}\right]\nonumber\\
&\quad+\left\langle\sum_{0<s\leq\tau}\int_0^1d\theta\,
\bm{\phi}^{\mathsf T}(\bm x(s^-)+\theta\bm z_s,s)\bm z_s\right\rangle.
\end{align}
Here we used that the It\^o integral has zero mean. The jump term is
\begin{align}
&\left\langle\sum_{0<s\leq\tau}\int_0^1d\theta\,\bm{\phi}^{\mathsf T}(\bm x(s^-)+\theta\bm z_s,s)\bm z_s\right\rangle\nonumber\\
&=\int_0^\tau dt\int d\bm x\,P(\bm x,t)\int d\bm z r(\bm{z},t)\nonumber\\
&\qquad\times\int_0^1d\theta\,\bm{\phi}^{\mathsf T}(\bm x+\theta\bm z,t)\bm z\nonumber\\
&=\int_0^\tau dt\int d\bm x\,\bm{\phi}^{\mathsf T}(\bm x,t)\bm J_\mathrm{act}(\bm x,t).
\end{align}
Integration by parts in the continuous term then gives
\begin{equation}\label{app:<V>}
\left\langle\int_0^\tau\bm{\phi}^{\mathsf T}\diamond d\bm x\right\rangle
=\int_0^\tau dt\int d\bm x\,\bm{\phi}^{\mathsf T}\bm{\mathcal J}.
\end{equation}
This proves Eq.~\eqref{rel:local_mean_vel_act}.

\section{Continuous--jump decomposition of the path probability}\label{app:pathintegral}
\setcounter{equation}{0}

The piecewise-continuous part of the trajectory follows the continuous Langevin equation. For a given jump history and initial position, its conditional path probability is given by the Onsager--Machlup formalism,
\begin{equation}
    \mathcal{P}[\Gamma_\mathrm{C} | \Gamma_\mathrm{J}, \boldsymbol{x}(0)]
    \propto e^{-\frac{\gamma}{T} \int_0^\tau dt\, S_\mathrm{OM}(\boldsymbol{x}(t),\dot{\boldsymbol{x}}_\mathrm{C}(t),t)},
\end{equation}
where the Onsager--Machlup action is
\begin{equation}
    S_\mathrm{OM}(\boldsymbol{x},\dot{\boldsymbol{x}}_\mathrm{C},t)
    =\frac14\left|\dot{\boldsymbol{x}}_\mathrm{C}-\frac{\boldsymbol{f}(\boldsymbol{x},t)}{\gamma}\right|^2
    +\frac{T}{2\gamma^2}\bm{\nabla}^{\mathsf T} \boldsymbol{f}(\boldsymbol{x},t).
\end{equation}
For the reversed continuous path, we similarly have
\begin{equation}
    \mathcal{P}_\mathrm{B}[\Gamma_\mathrm{C}^\dagger | \Gamma_\mathrm{J}^\dagger, \boldsymbol{x}(\tau)]
    \propto e^{-\frac{\gamma}{T}\int_0^\tau dt\,S_\mathrm{OM}(\boldsymbol{x}(t),-\dot{\boldsymbol{x}}_\mathrm{C}(t),t)}.
\end{equation}
Taking the ratio of the two expressions gives
\begin{equation}
    \ln\frac{\mathcal{P}_\mathrm{F}[\Gamma_\mathrm{C}|\Gamma_\mathrm{J},\boldsymbol{x}(0)]}
             {\mathcal{P}_\mathrm{B}[\Gamma_\mathrm{C}^\dagger|\Gamma_\mathrm{J}^\dagger,\boldsymbol{x}(\tau)]}
    =\frac1T\int_0^\tau\boldsymbol{f}^{\mathsf T}(\boldsymbol{x}(t),t)\circ d\boldsymbol{x}_\mathrm{C}(t).
\end{equation}
Including the ratio of the initial densities yields the continuous contribution to the path irreversibility in Eq.~\eqref{eq:log_ratio_pathP_conditional}.

The jump statistics are independent of the thermal noise and the initial position. For $n$ jumps with amplitudes $\boldsymbol z_k$ at times $t_k$, its probability density is
\begin{equation}
    \mathcal{P}_\mathrm{F}[\Gamma_\mathrm{J}]
    =e^{-\int_0^\tau\Lambda(t)dt}\prod_{k=1}^{n}r(\boldsymbol{z}_k,t_k).
\end{equation}
The waiting-time factors cancel in the path probability ratio because the backward process reverses the jump-rate protocol. The reversed jump at time $\tau-t_k$ has rate density $r^\dagger(-\boldsymbol z_k,\tau-t_k)=r(-\boldsymbol z_k,t_k)$, providing Eq.~\eqref{eq:log_ratio_pathP_discrete}.

\section{Excess--housekeeping decompositions}
\label{app:excess_comparison}
\setcounter{equation}{0}

\subsection{Dual dynamics and irreversibility-based decomposition}
\label{app:dual_excess}

The Fokker--Planck operator of the original process at time $t$ is
\begin{align}
    \mathcal{L}_t P(\boldsymbol{x},t)
    ={}&-\bm{\nabla}^{\mathsf T} \left[\frac{\boldsymbol f(\boldsymbol x,t)}{\gamma}P(\boldsymbol x,t)
       -\frac{T}{\gamma}\boldsymbol\nabla P(\boldsymbol x,t)\right]\nonumber\\
       &+\int d\boldsymbol z\,r(\boldsymbol z,t)
           [P(\boldsymbol x-\boldsymbol z,t)-P(\boldsymbol x,t)].
\end{align}
The corresponding operator of the dual dynamics is obtained from
\begin{equation}
    \mathcal{L}_t^\ddagger
    =\left(\frac{1}{P_\mathrm{s}(\boldsymbol{x},{\boldsymbol{\alpha}(t)})}
    \mathcal{L}_t
    P_\mathrm{s}(\boldsymbol{x},{\boldsymbol{\alpha}(t)})\right)^+,
\end{equation}
where the superscript $+$ denotes the Hermitian adjoint.
Using $\mathcal{L}_tP_\mathrm{s}=0$, we obtain
\begin{align}
    \mathcal{L}_t^\ddagger P(\boldsymbol{x},t)
    ={}&-\bm{\nabla}^{\mathsf T} \left[\frac{\boldsymbol f^\ddagger(\boldsymbol x,t)}{\gamma}P(\boldsymbol x,t)
       -{\frac{T}{\gamma}}\boldsymbol\nabla P(\boldsymbol x,t)\right]\nonumber\\
       &+\int d\boldsymbol z\,\bigl[
       r^\ddagger(\boldsymbol x-\boldsymbol z,\boldsymbol z,t)
       P(\boldsymbol x-\boldsymbol z,t)\nonumber\\
       &\hspace{40pt}-r^\ddagger(\boldsymbol x,\boldsymbol z,t)
       P(\boldsymbol x,t)\bigr],
\end{align}
where
\begin{align}
    \bm f^\ddagger(\boldsymbol x,t)
    &=-\bm f(\boldsymbol x,t)
      +{2T}\bm{\nabla}\ln P_\mathrm{s}(\boldsymbol x,{\boldsymbol{\alpha}(t)}),\nonumber\\
    r^\ddagger(\boldsymbol x,\boldsymbol z,t)
    &=r(-\boldsymbol z,t)\frac{P_\mathrm{s}(\boldsymbol x+\boldsymbol z,{\boldsymbol{\alpha}(t)})}{P_\mathrm{s}(\boldsymbol x,{\boldsymbol{\alpha}(t)})}.
    \label{eq:dual_coefficients_app}
\end{align}
Using the Onsager--Machlup formalism for the continuous trajectory segments, we obtain
\begin{align}\label{eq:log_ratio_path_prob_conti_dual}
    &\ln\frac{\mathcal{P}_\mathrm{F}[\Gamma_\mathrm{C}|\Gamma_\mathrm{J}, \boldsymbol{x}(0)]}{\mathcal{P}_\mathrm{B}^\ddagger[\Gamma_\mathrm{C}^\dagger|\Gamma_\mathrm{J}^\dagger, \boldsymbol{x}(\tau)]} \nonumber \\
    &= \int_0^\tau
    \boldsymbol{\nabla}^\mathsf{T} \ln P_\mathrm{s}(\boldsymbol{x},{\boldsymbol{\alpha}(t)}) \circ d\boldsymbol{x}_\mathrm{C}\nonumber\\
    &\quad+\int_0^\tau \left( \Lambda(t) - \Lambda^\ddagger(\boldsymbol{x}(t),t) \right)dt,
\end{align}
where
\begin{equation}
    \Lambda^\ddagger(\boldsymbol x,t)
    =\int d\boldsymbol z\,r^\ddagger(\boldsymbol x,\boldsymbol z,t).
\end{equation}
The path probability ratio for jump contributions gives
\begin{align}
    &\ln \frac{\mathcal{P}_\mathrm{F}[\Gamma_\mathrm{J}]}{\mathcal{P}_\mathrm{B}^\ddagger[\Gamma_\mathrm{J}^\dagger]}
    \nonumber\\
    &=\sum_{t_k\leq\tau}
        \ln\frac{r(\boldsymbol z_k,t_k)}{r^\ddagger(\boldsymbol x(t_k),-\boldsymbol z_k,t_k)}
        +\int_0^\tau[\Lambda^\ddagger(\boldsymbol x(t),t)-\Lambda(t)]dt\nonumber\\
    &=\sum_{t_k\leq\tau}
        \ln\frac{P_\mathrm{s}(\boldsymbol x(t_k),{\boldsymbol{\alpha}(t_k)})}
                 {P_\mathrm{s}(\boldsymbol x(t_k^-),{\boldsymbol{\alpha}(t_k)})}
        +\int_0^\tau[\Lambda^\ddagger(\boldsymbol x(t),t)-\Lambda(t)]dt,
\end{align}
where $\boldsymbol z_k=\boldsymbol x(t_k)-\boldsymbol x(t_k^-)$. The escape-rate terms cancel in the total ratio. Including the initial-density ratio and using the Marcus chain rule then gives Eq.~\eqref{eq:R_ex_explicit}.

\subsection{Current-based orthogonal decomposition}
\label{app:orthogonal_excess}

Our purpose is to find a decomposition of local mean velocity
\begin{equation}
    \boldsymbol{\mathcal V}(\boldsymbol{x},t)
    =\boldsymbol{\mathcal V}_\mathrm{ex}(\boldsymbol{x},t)
     +\boldsymbol{\mathcal V}_\mathrm{hk}(\boldsymbol{x},t),
\end{equation}
satisfying the orthogonality
\begin{equation}
   \langle \boldsymbol{\mathcal V}^\mathsf{T}_\mathrm{ex}(\boldsymbol{x},t)
   \boldsymbol{\mathcal V}_\mathrm{hk}(\boldsymbol{x},t)\rangle=0
\end{equation}
and
\begin{equation}
    \boldsymbol{\mathcal V}_\mathrm{ex,s}(\boldsymbol{x},t)
    \equiv\boldsymbol{\mathcal V}_\mathrm{ex}(\boldsymbol{x},t)|_{P=P_\mathrm{s}}=0
\end{equation}
at the stationary state.
Even in passive Langevin dynamics, this decomposition is not unique~\cite{dechant2022geometric,dechant2022coupling}. Here we focus on the extension of the Hatano--Sasa decomposition, which agrees with the irreversibility-based excess decomposition in the passive case.

This decomposition can be obtained by a minimization over an auxiliary force $\boldsymbol f^*$,
\begin{equation}
    \langle\dot{\mathcal S}_\mathrm{ex}(t)\rangle
    =\inf_{\boldsymbol f^*}\frac{\gamma}{T}
     \langle|\boldsymbol{\mathcal V}[P;\boldsymbol f^*]|^2\rangle
\end{equation}
with the constraint
\begin{equation}
    \bm{\nabla}^{\mathsf T} (P_\mathrm{s}\boldsymbol{\mathcal V}[P_\mathrm{s};\boldsymbol f^*])=0,
\end{equation}
where $\boldsymbol{\mathcal V}[P;\boldsymbol f^*]$ denotes the velocity evaluated with the probability density $P$ and the auxiliary force $\boldsymbol{f}^*$. By introducing
\begin{equation}
    \boldsymbol{A}(\boldsymbol{x},t)=\frac{\boldsymbol{f}(\boldsymbol{x},t)-\boldsymbol{f}^*(\boldsymbol{x},t)}{\gamma},
\end{equation}
we can rearrange the problem into
\begin{equation}
    \langle \dot{\mathcal{S}}_\mathrm{ex}(t) \rangle
    =\frac{\gamma}{T}\min_{\boldsymbol A}
    \langle|\boldsymbol{\mathcal V}-\boldsymbol A|^2\rangle
\end{equation}
with the constraint
\begin{equation}
    \bm{\nabla}^{\mathsf T} (P_\mathrm{s}\boldsymbol A)=0.
    \label{eq:app_pi_constraint}
\end{equation}
Introducing a scalar Lagrange multiplier $\mu(\boldsymbol{x},t)$, we write
\begin{align}
    L[\boldsymbol A,\mu]
    ={}&\frac{\gamma}{T}\int d\boldsymbol x\,P|\boldsymbol{\mathcal V}-\boldsymbol A|^2\nonumber\\
    &+2\int d\boldsymbol x\,\mu\,\bm{\nabla}^{\mathsf T} (P_\mathrm{s}\boldsymbol A).
\end{align}
Setting its variation with respect to $\boldsymbol A$ to zero gives
\begin{equation}
    \boldsymbol{\mathcal V}_\mathrm{hk}
    =\boldsymbol A^*=\boldsymbol{\mathcal V}
    +\frac{T}{\gamma}\frac{P_\mathrm{s}}{P}\bm{\nabla}\mu.
\end{equation}
Introducing
\begin{equation}
    \mu(\boldsymbol x,t)=g(\boldsymbol x,t)+g_\mathrm{act}(\boldsymbol x,t),
\end{equation}
we recover Eq.~\eqref{eq:orthogonal_excess_velocity_main}, where $g_\mathrm{act}$ is determined by
\begin{equation}
    \bm{\nabla}^{\mathsf T} \left(\frac{T}{\gamma}\frac{P_\mathrm{s}^2}{P}\bm{\nabla} g_\mathrm{act}\right)
    =-\bm{\nabla}^{\mathsf T} \left[P_\mathrm{s}(\boldsymbol V_\mathrm{act}-\boldsymbol V_\mathrm{act,s})\right].
\end{equation}

\subsection{Ordering of excess entropy productions}\label{app:positive_excess_gap}

The mean system entropy change rate can be expressed as
\begin{align}
    \langle \dot{S}_\mathrm{sys}(t) \rangle
    &= - \int d \boldsymbol{x} (\partial_t P(\boldsymbol{x},t))
    \ln P(\boldsymbol{x},t) \nonumber \\
    &=\int d\boldsymbol x\,\bm{\nabla}^{\mathsf T} (P\boldsymbol{\mathcal V})\ln P\nonumber\\
    &=-\langle(\boldsymbol{\nabla}\ln P)^{\mathsf T}\boldsymbol{\mathcal V}\rangle.
\end{align}
Along with $\langle\dot{\mathcal R}_\mathrm{em}\rangle=\langle(\boldsymbol{\nabla}\ln P_\mathrm{s})^{\mathsf T}\boldsymbol{\mathcal V}\rangle$, we obtain
\begin{equation}
    \langle \dot{\mathcal{R}}_\mathrm{ex} \rangle
    =-\langle(\boldsymbol{\nabla}\ln g)^{\mathsf T}\boldsymbol{\mathcal V}\rangle.
\end{equation}
Since the housekeeping velocity satisfies Eq.~\eqref{eq:app_pi_constraint}, we have
\begin{align}
    \langle \boldsymbol{\nabla}^{\mathsf T} \ln &g(\boldsymbol{x},t) \boldsymbol{\mathcal V}_\mathrm{hk}(\boldsymbol{x},t) \rangle \nonumber \\
    &= \int d\boldsymbol{x} P(\boldsymbol{x},t) \frac{\boldsymbol{\nabla}^{\mathsf T}g(\boldsymbol{x},t)}{g(\boldsymbol{x},t)} \boldsymbol{\mathcal V}_\mathrm{hk} (\boldsymbol{x},t) \nonumber \\
    &=\int d\boldsymbol x\,P_\mathrm{s}\boldsymbol{\mathcal V}_\mathrm{hk}^{\mathsf T}\boldsymbol{\nabla}g\nonumber\\
    &=-\int d\boldsymbol x\,g\,\bm{\nabla}^{\mathsf T} (P_\mathrm{s}\boldsymbol{\mathcal V}_\mathrm{hk})=0.
\end{align}
The mean irreversibility-based excess entropy production is therefore given by
\begin{equation}
    \langle \dot{\mathcal{R}}_\mathrm{ex} \rangle
    =-\langle(\boldsymbol{\nabla}\ln g)^{\mathsf T}\boldsymbol{\mathcal V}_\mathrm{ex}\rangle.
\end{equation}

Meanwhile, the difference between the mean velocity in the actual and instantaneous stationary states is
\begin{equation}
    \boldsymbol{\mathcal V}-\boldsymbol{\mathcal V}_\mathrm{s}
    =-\frac{T}{\gamma}\bm{\nabla}\ln g
      +\boldsymbol V_\mathrm{act}-\boldsymbol V_\mathrm{act,s}.
\end{equation}
Using this, the mean irreversibility-based excess entropy production can also be expressed as
\begin{align}
    \langle \dot{\mathcal R}_\mathrm{ex} \rangle
    =-\langle(\boldsymbol{\mathcal V}_\mathrm{s}
       +\boldsymbol V_\mathrm{act}-\boldsymbol V_\mathrm{act,s})^{\mathsf T}\boldsymbol{\nabla}\ln g\rangle
      +\frac{T}{\gamma}\langle|\bm{\nabla}\ln g|^2\rangle.
\end{align}
The stationary condition gives $\langle\boldsymbol{\mathcal V}_\mathrm{s}^{\mathsf T}\boldsymbol{\nabla}\ln g\rangle=0$.
In addition, at fixed $t$, the Marcus chain rule yields
\begin{align}
    \langle\boldsymbol V_\mathrm{act}^{\mathsf T}\boldsymbol{\nabla}\ln g\rangle
    &=\langle\bm{\nabla}^{\mathsf T}\ln g\diamond\boldsymbol\xi_\mathrm{act}\rangle \nonumber \\
    &= \int d\boldsymbol{x} d \boldsymbol{z}
    r(\boldsymbol{z},t) P(\boldsymbol{x})\nonumber\\
    &\quad\times(\ln g(\boldsymbol{x}+\boldsymbol{z}) - \ln g(\boldsymbol{x})).
\end{align}
Likewise,
\begin{align}
    \langle\boldsymbol V_\mathrm{act,s}^{\mathsf T}\boldsymbol{\nabla}\ln g\rangle
    &=\langle\boldsymbol V_\mathrm{act,s}^{\mathsf T}\boldsymbol{\nabla}g\rangle_\mathrm{s} \nonumber \\
    &= \int d\boldsymbol{x} d \boldsymbol{z}
    r(\boldsymbol{z},t) P_\mathrm{s}(\boldsymbol{x})
    (g(\boldsymbol{x}+\boldsymbol{z}) - g(\boldsymbol{x})).
\end{align}
Using $\ln u\leq u-1$ for $u>0$, we have
\begin{equation}
    g(\boldsymbol{x}) \ln \frac{g(\boldsymbol{x}+\boldsymbol{z})}{g(\boldsymbol{x})} - (g(\boldsymbol{x}+\boldsymbol{z}) - g(\boldsymbol{x})) \leq 0.
\end{equation}
Thus the active contribution is nonnegative, and
\begin{equation}
    \langle \dot{\mathcal R}_\mathrm{ex} \rangle
    \geq \frac{T}{\gamma} \langle |\boldsymbol{\nabla} \ln g|^2 \rangle.
\end{equation}
Combining the preceding inequalities with Cauchy--Schwarz gives
\begin{align}
    \langle\dot{\mathcal R}_\mathrm{ex}\rangle^2
    &\leq\langle|\boldsymbol{\mathcal V}_\mathrm{ex}|^2\rangle
         \langle|\boldsymbol{\nabla}\ln g|^2\rangle\nonumber\\
    &\leq\langle\dot{\mathcal S}_\mathrm{ex}\rangle
         \langle\dot{\mathcal R}_\mathrm{ex}\rangle.
\end{align}
Since both rates are nonnegative, this gives $\langle\dot{\mathcal S}_\mathrm{ex}\rangle\geq\langle\dot{\mathcal R}_\mathrm{ex}\rangle$.

\section{Lower bound under moment constraints}
\label{app:moment_refinements}
\setcounter{equation}{0}

To solve the minimization in Sec.~\ref{sec:moment_decomposition} under the first two moment constraints, we introduce the objective function
\begin{align}
    L[\boldsymbol{\mathcal V}]
    ={}&\langle|\boldsymbol{\mathcal V}|^2\rangle
     +\boldsymbol\mu^\mathsf T(\langle\boldsymbol{\mathcal V}\rangle-\dot{\boldsymbol m})\nonumber\\
    &+\mathrm{Tr}\left\{\mathbf M\left[
        \langle\boldsymbol{\mathcal V}\delta\boldsymbol x^\mathsf T
             +\delta\boldsymbol x\boldsymbol{\mathcal V}^\mathsf T\rangle
        -\dot{\mathbf C}\right]\right\},
\end{align}
where $\boldsymbol{\mu}(t)$ and $\mathbf{M}(t)$ are Lagrange multipliers.
The vanishing condition of its variation with respect to $\boldsymbol{\mathcal V}$ yields
\begin{equation}
    \boldsymbol{\mathcal V}_{2^\ast}
    =-\frac12\boldsymbol\mu+\mathbf B\delta\boldsymbol x,
\end{equation}
with $\mathbf B=-(\mathbf M+\mathbf M^\mathsf T)/2$.
The first constraint gives
\begin{equation}
    \boldsymbol\mu=-2\dot{\boldsymbol m}.
\end{equation}
The second constraint becomes
\begin{equation}
    \langle\boldsymbol{\mathcal V}_{2^\ast}\delta\boldsymbol x^\mathsf T
       +\delta\boldsymbol x\boldsymbol{\mathcal V}_{2^\ast}^\mathsf T\rangle
    =\mathbf B\mathbf C+\mathbf C\mathbf B=\dot{\mathbf C}.
\end{equation}
This yields the Lyapunov equation and the optimal velocity in Eqs.~\eqref{eq:moment_velocity_nd_main} and \eqref{eq:moment_optimal_velocity_main}, respectively.

Using the continuity equation, the covariance derivative can be written as
\begin{equation}
    \dot{\mathbf C}(t)
    =\langle\boldsymbol{\mathcal V}\delta\boldsymbol x^\mathsf T
       +\delta\boldsymbol x\boldsymbol{\mathcal V}^\mathsf T\rangle.
\end{equation}
The actual and optimal velocities satisfy the same moment constraints, so
\begin{equation}
    \langle\delta\boldsymbol{\mathcal V}\rangle=0,\qquad
    \langle\delta\boldsymbol{\mathcal V}\delta\boldsymbol x^\mathsf T
       +\delta\boldsymbol x\delta\boldsymbol{\mathcal V}^\mathsf T\rangle=0,
\end{equation}
where $\delta\boldsymbol{\mathcal V}=\boldsymbol{\mathcal V}-\boldsymbol{\mathcal V}_{2^\ast}$.
The orthogonal relation is therefore obtained as
\begin{align}
    \langle\boldsymbol{\mathcal V}_{2^\ast}^\mathsf T\delta\boldsymbol{\mathcal V}\rangle
    &=\dot{\boldsymbol m}^\mathsf T\langle\delta\boldsymbol{\mathcal V}\rangle\nonumber\\
    &\quad+\frac12\mathrm{Tr}\left\{\mathbf B\langle
       \delta\boldsymbol{\mathcal V}\delta\boldsymbol x^\mathsf T
       +\delta\boldsymbol x\delta\boldsymbol{\mathcal V}^\mathsf T\rangle\right\}=0.
\end{align}

\section{Entropic bound on the jump contribution}
\label{app:entropic_jump}

Using the antisymmetric relation for the auxiliary function $\ell(\boldsymbol{x},\boldsymbol{z},t)$,
\begin{align}
        \ell (\bm{x}+\bm{z},-\bm{z},t) &= -\int_0^1 d\theta
    \bm{\phi}^{\mathsf T}(\bm{x} + (1-\theta) \bm{z},t) \bm{z} \nonumber \\&= - \ell (\bm{x},\bm{z},t),
\end{align}
the mean jump contribution can be written as
\begin{align}
    \langle \dot{\Phi}_\mathrm{J}(t) \rangle
    &= \int d\bm{x} \int_0^1 d\theta \int d\bm{z} r(\bm{z},t)
    \bm{\phi}^{\mathsf T}(\bm{x},t) \bm{z} P(\bm{x}-\theta \bm{z},t) \nonumber \\
    &=
    \int d\bm{x} \int d\bm{z} \,\ell(\bm{x},\bm{z},t) r(\bm{z},t) P(\bm{x},t)\ \nonumber \\
&= \frac{1}{2} \int d \bm{x} \int d \bm{z}
    \ell(\bm{x}, \bm{z},t) j(\bm{x},\bm{z},t),
\end{align}
where
\begin{eqnarray}
    j(\bm{x},\bm{z},t) \equiv
    r(\bm{z},t) P(\bm{x},t) - r(-\bm{z},t) P(\bm{x}+\bm{z},t).
\end{eqnarray}
Applying the Cauchy--Schwarz inequality, we obtain
\begin{eqnarray}
    \langle \dot{\Phi}_\mathrm{J}(t) \rangle^2
    \leq \psi_{\phi} (t) \int d\bm{x} \int d\bm{z}
    \frac{(j(\bm{x},\bm{z},t))^2}{a(\bm{x},\bm{z},t)}.
\end{eqnarray}
Using the logarithmic inequality
\begin{eqnarray}
    \frac{(A-B)^2}{A+B} \leq \frac{1}{2} (A-B)\ln \frac{A}{B}
\end{eqnarray}
for $A,B>0$,
we arrive at
\begin{eqnarray}\label{eq:epb_R_j}
    \langle \dot{\Phi}_\mathrm{J}(t) \rangle^2
    \leq \psi_{\phi} (t) \dot{\mathcal R}_\mathrm{J} (t).
\end{eqnarray}

\section{Numerical simulation of the translating trap}\label{app:numericalexample}

\setcounter{equation}{0} 
 
We simulate trajectories with a fixed-step Euler--Maruyama scheme for the continuous dynamics and independently sampled compound Poisson increments. By dividing the total time $\tau$ into $n$ intervals of length $\Delta t=\tau/n=0.01$, the system is numerically updated according to
\begin{align}\label{EM}
    x(t_{i+1})&=x(t_i) + \Delta x_{\mathrm{C}} (t_i) + \sum_{j=1}^{N_i}A_{ij}, \\
    \Delta x_{\mathrm{C}} (t_i) &= -\frac{k}{\gamma}[x(t_i)-\lambda(t_i)]\Delta t
    +\sqrt{\frac{2T\Delta t}{\gamma}}W_i.
\end{align}
Here $t_i=i\Delta t$ for $i=0,1,\dots,n$, and the $W_i$ are independent standard Gaussian random variables. The number $N_i$ of active jumps in $[t_i,t_{i+1}]$ is Poisson distributed with mean $\Lambda_0\Delta t$, and each amplitude $A_{ij}$ is sampled independently from $\mathcal N(\mu,\sigma^2)$. Each direction uses $N=2\times10^5$ trajectories initialized independently from its passive equilibrium distribution.

We evaluate $\beta(\mathcal W-\Delta F)$ from the continuous and jump contributions, using
\begin{align}\label{eq:app_sigma}
\beta(\mathcal W-\Delta F)
=&\frac1T\int_0^\tau f(x(t),t)\circ dx_{\rm C}(t)\nonumber\\
&+\sum_{t_j<\tau}\ln\frac{r(z_j)}{r(-z_j)}
+\ln\frac{P_{\rm eq}(x(0),\lambda(0))}
{P_{\rm eq}(x(\tau),\lambda(\tau))}.
\end{align}
The continuous Stratonovich contribution is approximated by
\begin{align}
&\frac1T\int_0^\tau f(x(t),t)\circ dx_{\rm C}(t)
 \nonumber \\ &\simeq \frac1T\sum_{i=0}^{n-1}
\frac{f(x(t_{i+1}),t_{i+1})
+f(x(t_i),t_i)}{2}\,\Delta x_{\rm C}(t_i).
\label{eq:translating_trap_estimator}
\end{align}
For Gaussian amplitudes, the jump-asymmetry contribution becomes
\begin{equation}
\sum_{t_j<\tau}\ln\frac{r(z_j)}{r(-z_j)}
=\sum_{i=0}^{n-1}\sum_{j=1}^{N_i}\frac{2\mu A_{ij}}{\sigma^2}.
\end{equation}

\section{Free-energy estimation with empirical jump statistics}
\label{app:measured_jump_free_energy}
\setcounter{equation}{0}

We use the records in \texttt{Jump\_dynamics/qy\_200.mat} from the public dataset of Williams \emph{et al.}~\cite{williams2022data}.
The experimental data have a spatial resolution of $0.55~\mu\mathrm{m}$ and a temporal resolution of $0.1~\mathrm{s}$.
We select $64\,949$ jumps whose initial distance from the nearest wall lies in the range $(60,100)~\mu\mathrm{m}$.
For both sides of the channel, the transverse displacement is defined to be positive when directed away from the nearest wall and negative otherwise. We combine the data from both sides using this sign convention.
The selected displacements have a mean of $-0.0227~\mu\mathrm{m}$ and a root-mean-square value of $4.662~\mu\mathrm{m}$.

The normalized jump-amplitude density $\rho(z)$ is estimated by minimum-count adaptive binning. We start from equal-width bins of $0.25\,\mu\mathrm{m}$ and scan pairs of bins mirrored about the origin, proceeding symmetrically outward. If either bin in a pair contains fewer than five samples, both bins are merged with their respective next outer neighbors, preserving mirror-symmetric bin edges. Any remaining outermost bins that do not satisfy this criterion are merged with the adjacent inner bins. This gives 218 bins with symmetric edges but independently estimated positive and negative probabilities, without imposing $\rho(z)=\rho(-z)$.

Let $[b_i,b_{i+1})$ denote a final bin, $n_i$ its measured count, and $N_{\rm obs}=64\,949$ the total number of selected amplitudes. The density is
\begin{equation}
 \begin{aligned}
 p_i&=\frac{n_i}{N_{\rm obs}},\qquad
 \Delta b_i=b_{i+1}-b_i,\\
 \rho(z)&=\frac{p_i}{\Delta b_i},
 \qquad b_i\leq z<b_{i+1}.
 \end{aligned}
 \label{eq:measured_noise_histogram}
\end{equation}
At each jump, a bin $i$ is selected with probability $p_i$, and the jump amplitude is sampled as $z=b_i+u\Delta b_i$, where $u$ is uniform on $[0,1)$.

The jump rate is adopted from the
mean of four exponential waiting-time rates fitted to waiting times
between 2 and 30~s in the source data for the selected spatial
interval. Shorter and longer waiting times are excluded because their
statistics deviate from those of a Poisson process~\cite{williams2022confinement}.
The measured mean duration of the selected events is $1.12~\mathrm{s}$.

The stiffness $\lambda(t)$ follows the forward schedule
\begin{equation}
\begin{aligned}
\lambda(t)&=\lambda_0+\frac{n+1/2}{M}(\lambda_1-\lambda_0),\\
&t_n\le t<t_{n+1},\qquad n=0,\ldots,M-1,
\end{aligned}
\label{eq:measured_noise_protocol}
\end{equation}
where $t_n=n\tau/M$ and $M=64$. The endpoint values are $\lambda(0^-)=\lambda_0$ and $\lambda(\tau)=\lambda_1$; the backward protocol reverses all holds and stiffness changes.

Between successive jumps and stiffness changes, the dynamics follow an Ornstein--Uhlenbeck process at fixed $\lambda$, because the protocol is piecewise constant.
During the time interval $h$ between successive jump or stiffness-change events, the position is therefore updated by the exact solution
\begin{equation}
 x'=e^{-\lambda h/\gamma}x+
 \sqrt{\frac{T}{\lambda}\left(1-e^{-2\lambda h/\gamma}\right)}\,\eta,
 \qquad \eta\sim\mathcal N(0,1),
 \label{eq:measured_noise_ou}
\end{equation}
where $x$ and $x'$ are the positions at the start and end of the interval.

The work and active correction are computed by
\begin{align}
W
&=\frac12\sum_{n=0}^{M}
[\lambda(t_n)-\lambda(t_n^-)]x(t_n)^2,
\label{eq:measured_noise_work}\\
\mathcal R_{\mathrm{act}}
&=\sum_{j=1}^{N_\tau}
\left[
\frac{\lambda(t_j)}{T}
\left(x(t_j^-)z_j+\frac{z_j^2}{2}\right)
+\ln\frac{\rho(z_j)}{\rho(-z_j)}
\right],
\label{eq:measured_noise_Ract}
\end{align}
where $t_n=n\tau/M$ denotes a stiffness-switching time and $t_j$ and $z_j=x(t_j)-x(t_j^-)$ denote the time and amplitude of the $j$th jump.

For $N$ forward trajectories, the generalized Jarzynski estimate is
\begin{equation}
    \widehat{\Delta F}_{\rm J}=-T\ln\left[\frac{1}{N}\sum_{i=1}^N e^{-\beta\mathcal W_i^{\rm F}}\right].
\end{equation}
For equal numbers $N$ of forward and backward trajectories, the estimate based on the generalized Crooks relation~\cite{shirts2003equilibrium} is obtained by solving
\begin{equation}
\begin{aligned}
\sum_{i=1}^N\frac{1}{1+e^{\beta(\mathcal W_i^{\rm F}-\widehat{\Delta F})}}
&=\sum_{i=1}^N\frac{1}{1+e^{\beta(\mathcal W_i^{\rm B}+\widehat{\Delta F})}}.
\end{aligned}
\end{equation}
For comparison, the estimate based on the conventional Crooks relation is obtained by replacing $\mathcal W$ with $W$ in this equation.
The numerical results are obtained
from 20 independent batches of trajectories.
For each sample size $N$ in Fig.~3(a), the Crooks-based
estimates use $N$ trajectories from each process,
whereas the Jarzynski estimate uses $N$ forward
trajectories.
For the estimates shown in Fig.~3(b), we use
$N=10^6$, $2\times10^6$, and $10^6$ trajectories
per process in each batch for $\lambda_1/\lambda_0=2$,
$4$, and $8$, respectively.
The results are averaged over the 20 batches, and
error bars associated with batch-to-batch variations
are omitted because these variations are negligible.

\section{Fourier analysis of harmonic cycles}
\label{app:active_energy_converter}
\setcounter{equation}{0}

For the harmonic cycles, $r(z,t)=\Lambda(t)\rho(z)$ with a time-independent Gaussian jump-amplitude density $\rho(z)$. The mean work rate is
\begin{equation}
    \langle \dot{W} (t)\rangle
    = \frac{1}{2} \dot{\lambda} (t) \left( C(t) + m^2(t) \right).
\end{equation}
The mean rate of the irreversibility-based active correction is
\begin{align}
    \langle \dot{\mathcal R}_\mathrm{act} (t) \rangle
    &= \Lambda(t)\int dz\,\rho(z)\nonumber\\ &\quad\times\left(\frac{\langle U(x+z,t)-U(x,t)\rangle}{T}+\ln\frac{\rho(z)}{\rho(-z)}\right) \nonumber \\
    &= \Lambda(t) \left( \frac{\lambda(t)}{T} \left( \mu m(t) + \frac{\mu^2+\sigma^2}{2} \right) + \frac{2 \mu^2}{\sigma^2} \right).
\end{align}
Thus, the mean work and active correction can be obtained from the mean and variance of the particle position.
Their evolution is governed by
\begin{align}
    \dot{m}(t) &= - \frac{\lambda(t)}{\gamma} m(t) + \Lambda(t) \mu , \\
    \dot{C}(t) &= -\frac{2 \lambda(t)}{\gamma} C(t) + 2 \frac{T}{\gamma} + \Lambda(t) (\mu^2 + \sigma^2) .
    \label{eq:time_evolve_C}
\end{align}
These are closed linear equations, and thus their formal solutions are
\begin{align}
    m(t) &= m(0) G(t,0) + \int_0^t dt' \Lambda(t')\mu G(t,t'), \\
    C(t) &= C(0) G^2(t,0) \nonumber \\ & \quad+ \int_0^t dt' \left(2 \frac{T}{\gamma} + \Lambda(t') (\mu^2 + \sigma^2) \right) G^2(t,t'),
\end{align}
where
\begin{equation}
    G(t,t') = \exp \left \{ -\frac{1}{\gamma}\int_{t'}^t \lambda(u)du \right \}.
\end{equation}
For a protocol with constant stiffness-changing rate $\dot{\lambda}=(\lambda_2 - \lambda_1)/\tau_1$, the propagator becomes
\begin{equation}
    G(t,t') = \exp \left \{ -\frac{(t-t')(2\lambda_1+\dot{\lambda} (t+t'))}{2\gamma}\right \}.
\end{equation}
We numerically integrate these exact moment solutions to obtain $\langle W(t)\rangle$ and $\langle\mathcal R_\mathrm{act}(t)\rangle$.

The current-based active correction additionally requires the probability density $P(x,t)$ and the active-jump contribution to the probability current $J_\mathrm{act}(x,t)$.
In the examples, the probability density satisfies
\begin{align}
\partial_tP={}& \frac{\lambda(t)}{\gamma}\partial_x(xP)+\frac{T}{\gamma}\partial_x^2P\nonumber\\
&+\Lambda(t)\left[\int dz\,\rho(z)P(x-z,t)-P(x,t)\right].
\label{eq:fourier_fp}
\end{align}
Fourier transformation gives
\begin{align}
\partial_t \hat{P}+\frac{\lambda(t)}{\gamma} k\partial_k \hat{P}
={}&\left[-\frac{T}{\gamma}k^2+\Lambda(t)(\widehat\rho(k)-1)\right]\hat{P},
\label{eq:fourier_transport}
\end{align}
where
\begin{equation}
\hat{P}(k,t)=\int dx\,e^{ikx}P(x,t),
\end{equation}
\begin{equation}
\hat{\rho}(k)=\int d z e^{i k z} \rho(z)=e^{i\mu k-\sigma^2k^2/2}.
\label{eq:fourier_convention}
\end{equation}
The method of characteristics gives the exact solution
\begin{align}
\hat{P}(k,t)={}&\hat{P}(kG(t,0),0)\exp\Bigg[
-\frac{T}{\gamma}k^2\int_0^tG(t,s)^2\,ds\nonumber\\
&+\int_0^t\Lambda(s)\bigl[\widehat\rho(kG(t,s))-1\bigr]ds
\Bigg].
\label{eq:fourier_solution}
\end{align}
The Fourier transform of the active-jump contribution is
\begin{equation}
    \hat{J}_\mathrm{act} (k,t) = \Lambda(t) \frac{\hat{\rho}(k)-1}{ik} \hat{P}(k,t).
\end{equation}
Numerical inverse Fourier transformation then provides $P(x,t)$ and $J_\mathrm{act}(x,t)$ for evaluating $\langle\dot{\mathcal S}_\mathrm{act}\rangle$.

For the first cyclic example, we also evaluate $\mathcal I$ and $\mathcal S_{2^\ast}$. To obtain the instantaneous stationary distribution, we freeze $\lambda$ and $\Lambda$ at their current values and take the long-time limit. The propagator then becomes
\begin{equation}
    G(t,t') = e^{-\frac{\lambda(t)}{\gamma}(t-t')}.
\end{equation}
Taking the long-time limit gives
\begin{align}
&\hat{P}_\mathrm{s}(k,\lambda(t),\Lambda(t)) \nonumber \\
&=\exp\biggl[-\frac{Tk^2}{2\lambda(t)}+\frac{\gamma\Lambda(t)}{\lambda(t)}\int_0^1\frac{du}{u}
\left(e^{i\mu ku-\sigma^2k^2u^2/2}-1\right)\biggr].
\label{eq:stationary_cf_excess}
\end{align}
We obtain $P_{\rm s}(x,\lambda(t),\Lambda(t))$ by inverse Fourier transformation and evaluate
\begin{equation}
\dot{\mathcal I}
=\int dx\,\mathcal J(x,t)
\left[\partial_x\ln P_{\rm s}(x,\lambda(t),\Lambda(t))+\frac{\lambda(t)x}{T}\right].
\label{eq:excess_numerical_current}
\end{equation}

From Eqs.~\eqref{eq:moment_velocity_nd_main} and \eqref{eq:time_evolve_C}, we also obtain
\begin{equation}
    B(t) = \frac{\dot{C}(t)}{2C(t)} .
\end{equation}
The corresponding moment-resolved entropy production rate is
\begin{equation}
    \langle \dot{\mathcal S}_{2^\ast} (t) \rangle
    = \frac{\gamma}{T} \left ( \dot{m}^2(t) + \frac{\dot{C}^2(t)}{4C(t)} \right).
\end{equation}
This quantity requires only the mean and variance of position.

For the second cycle, the quasistatic work follows from the stationary moments at frozen control parameters. Setting the right-hand sides of the moment evolution equations to zero gives
\begin{align}
    m_\mathrm{qs} (t) &= \gamma \frac{\Lambda(t) \mu}{\lambda(t)}, \label{eq:m_qs} \\
    C_\mathrm{qs} (t) &= \gamma \frac{2 \frac{T}{\gamma} + \Lambda(t) (\mu^2 + \sigma^2)}{2\lambda(t)}.
\end{align}
The corresponding work rate is
\begin{equation}
    \langle  \dot{W} (t) \rangle_\mathrm{qs}
    = w(\lambda(t);\Lambda(t)) \dot{\lambda}(t),
\end{equation}
where
\begin{equation}
    w(\lambda;\Lambda) = \frac{1}{2} \left (\gamma \frac{2 \frac{T}{\gamma} + \Lambda (\mu^2 + \sigma^2)}{2\lambda} + \left( \frac{\gamma \Lambda \mu}{\lambda} \right)^2 \right ).
\end{equation}
Integrating over active expansion and passive compression, we obtain
\begin{align}
    -\langle W \rangle_\mathrm{qs}
    &= -\int_{\lambda_1}^{\lambda_2} w(\lambda;\Lambda_0) d\lambda -\int_{\lambda_2}^{\lambda_1} w(\lambda;0) d\lambda \nonumber \\
    &= \frac{\gamma \Lambda_0 (\sigma^2+\mu^2)}{4} \ln \frac{\lambda_1}{\lambda_2} + \frac{(\gamma \Lambda_0 \mu)^2}{2} \left(\frac{1}{\lambda_2}-\frac{1}{\lambda_1} 
    \right).
\label{eq:attainability_slow_work}
\end{align}

\section{Attainability of work bounds}\label{app:attainability}

\subsection{Current-based work bound}\label{app:slow_cycle}

In the second cycle example, the current-based work bound is attained in the quasistatic limit.
In this limit, the probability distribution approaches the instantaneous stationary state as
\begin{equation}
    P(x,t) = P_\mathrm{s}(x,\lambda(t),\Lambda(t)) + \mathcal{O} (\tau_1^{-1}).
\end{equation}
Since probability current vanishes at the instantaneous stationary state, it follows that $\mathcal{V}(x,t) = \mathcal{O}(\tau_1^{-1})$ and
\begin{equation}
    \langle \mathcal{S}(\tau) \rangle
    = \frac{\gamma}{T} \int_0^\tau dt\, \langle \mathcal{V}^2(x,t) \rangle=\mathcal{O}(\tau_1^{-1}).
\end{equation}
Hence the current-based work bound is asymptotically saturated.

In contrast, the leading-order term of the quasistatic irreversibility rate is
\begin{equation}
    \langle \dot{\mathcal R}(t) \rangle_{\rm qs}
    = \frac{\Lambda(t) \lambda(t)}{T} \left ( \mu m_\mathrm{qs}(t) + \frac{\sigma^2+\mu^2}{2} \right) + \frac{2\Lambda(t)\mu^2}{\sigma^2}.
\end{equation}
Here we used that the mean rates of system and generalized medium entropy change vanish at leading order in the quasistatic limit.
Equation~\eqref{eq:m_qs} then gives
\begin{equation}
    \langle \dot{\mathcal R}(t) \rangle_{\rm qs}
    \geq \frac{\Lambda(t) \lambda(t) \sigma^2}{2T} \geq 0.
\end{equation}
Thus, irreversibility persists during contact with the active bath, and the entropy production accumulated over the cycle grows linearly with $\tau_1$, $\langle\mathcal R(\tau)\rangle=\mathcal O(\tau_1)$.

\subsection{Irreversibility-based work bound}\label{app:rare_pulse}

For the final example, the Fourier transform of the density after active charging is
\begin{align}
    \hat{P}(k,\delta)
    &= e^{-\frac{Tk^2}{2\lambda_2}}
    \exp \Bigg\{ \int_0^\delta ds\,\Lambda(s) \nonumber\\
    &\qquad\times\left( e^{-\frac{1}{2}\sigma^2 k^2 e^{-2(\delta-s)/\tau_\mathrm{R}}}-1 \right) \Bigg\} \nonumber \\
   & \simeq (1-\nu_\mathrm{J})e^{-\frac{Tk^2}{2\lambda_2}}+\nu_\mathrm{J}e^{-\frac{\sigma_\delta^2 k^2}{2}},
\end{align}
where $\nu_\mathrm{J}=(\delta/\tau_\mathrm{R})^2$ and
\begin{equation}
    \sigma_\delta^2 = \frac{T}{\lambda_2}+\sigma^2=\frac{T}{\lambda_2}\left(1+\frac{2}{\nu_\mathrm{J}}\right).
\end{equation}
At this order, the inverse transform gives the Gaussian mixture
\begin{equation}
    P(x,\delta) \simeq P_\mathrm{mix}(x,\delta)=(1-\nu_\mathrm{J})P(x,0)+\nu_\mathrm{J}P_1(x,\delta),
\end{equation}
where
\begin{equation}
    P_1(x,\delta) = \frac{1}{\sqrt{2\pi \sigma_\delta^2}} e^{-\frac{1}{2\sigma_\delta^2}x^2}.
\end{equation}
For this leading-order mixture, the concavity of Shannon entropy gives
\begin{equation}
    S[P_\mathrm{mix}(x,\delta)] \geq (1-\nu_\mathrm{J}) S[P(x,0)] + \nu_\mathrm{J} S[P_1(x,\delta)].
\end{equation}
The mixture-entropy upper bound similarly gives
\begin{align}
    S[P_\mathrm{mix}(x,\delta)] &\leq (1-\nu_\mathrm{J}) S[P(x,0)] \nonumber\\
    &\quad + \nu_\mathrm{J} S[P_1(x,\delta)] + H(\nu_\mathrm{J}),
\end{align}
where
\begin{equation}
    H(\epsilon) = -\epsilon \ln \epsilon - (1-\epsilon) \ln (1-\epsilon).
\end{equation}
Using
\begin{align}
    &\lim_{\nu_\mathrm{J}\to0}\nu_\mathrm{J}\bigl(S[P_1(x,\delta)]-S[P(x,0)]\bigr) \nonumber\\
    &\quad=\lim_{\nu_\mathrm{J}\to0}\frac{\nu_\mathrm{J}}{2}\ln\left(1+\frac{2}{\nu_\mathrm{J}}\right)=0,
\end{align}
we find that the entropy change vanishes for the leading-order mixture,
\begin{equation}
    \lim_{\delta \rightarrow 0} S[P_\mathrm{mix}(x,\delta)] = S[P(x,0)].
\end{equation}
Equation~\eqref{eq:example_recovered_free_energy} then gives 
\begin{align}
 -\langle W \rangle &= -T\bigl(S[P(x,\delta)]-S[P(x,0)]\bigr) \nonumber\\
 &\quad+\frac{\lambda_2}{2}\left(\langle x^2\rangle_\delta-\langle x^2\rangle_0\right) \\
 &= -T\bigl(S[P(x,\delta)]-S[P(x,0)]\bigr) \nonumber\\
 &\quad+\frac{\lambda_2}{2}\left(\langle x^2\rangle_\delta-\frac{T}{\lambda_2}\right),
\end{align}
where
\begin{align}
    \langle x^2 \rangle_\delta &= \frac{T}{\lambda_2}\left[1+\frac{1-e^{-2\delta/\tau_\mathrm{R}}}{\delta/\tau_\mathrm{R}}\right] \nonumber\\
    &= \frac{T}{\lambda_2}\left[3+\mathcal O(\delta/\tau_\mathrm{R})\right].
\end{align}
Using the leading-order entropy result, we obtain
\begin{equation}
    \lim_{\delta \rightarrow 0} (-\langle W \rangle)
    = T\langle \mathcal{R}_\mathrm{act} \rangle = T.
\end{equation}

Finally, we show that the current-based entropy production diverges in the same limit.
Writing $m_2(t)=\langle x^2(t)\rangle$ and applying the entropic bound with $\phi(x)=x$, we obtain
\begin{equation}
    \langle x(t) \diamond\dot{x}(t) \rangle^2
    = \frac{\dot{m}_2(t)^2}{4} \leq \frac{T}{\gamma}m_2(t) \langle \dot{\mathcal{S}}(t) \rangle.
\end{equation}
The Cauchy--Schwarz inequality further gives
\begin{align}
    \left( \sqrt{m_2(\delta)}-\sqrt{m_2(0)} \right)^2
    &= \left( \int_0^\delta dt \frac{\dot{m}_2(t)}{2 \sqrt{m_2(t)}} \right)^2 \nonumber \\
    &\leq \delta \int_0^\delta dt\,\frac{\dot{m}_2(t)^2}{4 m_2(t)}.
\end{align}
Using $m_2(0)=T/\lambda_2$ and the result $m_2(\delta)\to3T/\lambda_2$ as $\delta\to0$, we find that the total current-based entropy production diverges at least as fast as $\tau_\mathrm{R}/\delta$,
\begin{align}
    \langle \mathcal{S}\rangle
    \geq \frac{\gamma}{T}\frac{\left( \sqrt{m_2(\delta)}-\sqrt{m_2(0)} \right)^2}{\delta}
    \sim \frac{\tau_\mathrm{R}}{\delta}(\sqrt{3}-1)^2.
\end{align}
Hence, the current-based work bound also diverges.

%

\end{document}